\pdfoutput=1
\documentclass[10pt,twocolumn,twoside]{IEEEtran}

\usepackage[T1]{fontenc}
\usepackage{mathtools,amssymb}

\usepackage{amsthm}
\usepackage{graphicx}
\usepackage{booktabs}
\usepackage{cite}
\usepackage{algorithm}
\usepackage{algpseudocode}
\usepackage{tikz}
\usetikzlibrary{arrows.meta}
\definecolor{propblue}{rgb}{0,0.30,1}
\definecolor{figgray}{rgb}{0.35,0.35,0.35}

\newcommand{\R}{\mathbb{R}}
\newcommand{\M}{\mathcal{M}}
\newcommand{\Ds}{D_s}
\newcommand{\Ubox}[1]{\mathcal{U}_{#1}}
\newcommand{\unom}[1]{\mathbf{u}_{\mathrm{nom},#1}}
\newcommand{\margin}[1]{\delta_{#1}}
\newcommand{\Y}{\mathcal{Y}}
\newcommand{\Yint}{\mathcal{Y}^{\circ}}
\newcommand{\bone}{\mathbf{1}}
\newcommand{\norm}[1]{\lVert #1\rVert}
\newcommand{\abs}[1]{\lvert #1\rvert}
\newcommand{\T}{\top}

\theoremstyle{plain}
\newtheorem{theorem}{Theorem}
\newtheorem{lemma}{Lemma}
\newtheorem{proposition}{Proposition}
\theoremstyle{definition}
\newtheorem{assumption}{Assumption}
\newtheorem{problem}{Problem}
\newtheorem{example}{Example}
\theoremstyle{remark}
\newtheorem{remark}{Remark}
\makeatletter
\def\section{\@startsection{section}{1}{\z@}{2.0ex plus 1ex minus 1ex}%
{0.5ex plus 0.6ex minus 0ex}{\normalfont\normalsize\centering\scshape}}%
\def\subsection{\@startsection{subsection}{2}{\z@}{2.2ex plus 1ex minus 1ex}%
{0.5ex plus .4ex minus 0ex}{\normalfont\normalsize\itshape}}%
\g@addto@macro\normalsize{%
  \setlength{\abovedisplayskip}{0.9ex plus 3pt minus 1pt}%
  \setlength{\belowdisplayskip}{0.9ex plus 3pt minus 1pt}%
  \setlength{\belowdisplayshortskip}{0.9ex plus 3pt minus 1pt}}
\makeatother

\title{
Distributed Control Barrier Functions with\\
Feasibility-Preserving Adaptive Allocation}

\author{Ming Li, Nicola De Carli, and Dimos V. Dimarogonas%
\thanks{This work was supported by the Swedish Foundation for Strategic Research (SSF),
the Swedish Research Council (VR), and the Knut and Alice Wallenberg Foundation (KAW).}%
\thanks{The authors are with the Division of Decision and Control Systems, EECS, KTH Royal
Institute of Technology, 10044 Stockholm, Sweden (e-mail: ming3@kth.se; ndc@kth.se;
dimos@kth.se). Corresponding author: Ming Li.}%
}

\begin{document}
\maketitle

\begin{abstract}
Distributed implementations of control barrier function (CBF)-based quadratic programs (QPs) for multi-agent systems allocate each coupling constraint among the agents involved. Every agent then enforces its own share through a local QP. Recent methods negotiate this allocation online to converge to the centralized optimum. However, they assume that every local QP is feasible for every allocation, which is not guaranteed even when the centralized QP is feasible. In this paper, we propose a feasibility-preserving distributed allocation approach to address this issue. Specifically, we quantify local feasibility through a feasibility margin computed by each agent via a local convex program, and incorporate these margins into the negotiation through a logarithmic barrier. We show that, for a frozen state, when initialized at a strictly feasible allocation, the resulting flow keeps every local QP strictly feasible and converges to within a tunable gap of the centralized optimum. Moreover, along closed-loop trajectories, the continuous-time flow preserves strict feasibility, and hence safety at all times, for every positive gain under uniform strict feasibility of the centralized QP. Finally, the effectiveness of the approach is demonstrated through a multi-robot reach--avoid task with pairwise and collective constraints.
\end{abstract}


\section{Introduction}\label{sec:intro}

In recent years, control barrier functions (CBFs) have attracted significant attention in
safety-critical control due to their ability to enforce safety in real time through a quadratic
program (QP) that minimally modifies a nominal input \cite{ames2017cbf}. This QP depends only on
the current state and is solved locally. In multi-agent systems, however, a safety constraint
involves the inputs of several agents and cannot be enforced by any agent individually
\cite{wang2017safety,glotfelter2017nonsmooth}. The resulting CBF-QP is centralized, and solving it on a central
node compromises the scalability and the robustness of the team. This motivates distributed
implementations, in which each agent computes its own input from its own information and that
of its neighbors.

Existing distributed implementations fall into two lines of work. First, pre-allocation
\cite{wang2017safety,lindemann2020stl} allocates each coupling constraint among
its agents by a fixed rule. Every agent then enforces its own part through a local QP without
negotiating the allocation, yielding a safe but generally conservative implementation whenever
the local QPs remain feasible. As an alternative, adaptive allocation
\cite{tan2025violation,liu2026violation,decarli2024connectivity,mestres2024safe,cheng2026timevarying}
negotiates the allocation online through local information exchange to converge to the centralized
optimum. However, the feasibility of the local QPs also depends on the allocation, and existing methods
assume it for every allocation, which holds in
\cite{tan2025violation,liu2026violation} under unconstrained inputs and linearly independent
constraint rows. This assumption does not hold under bounded inputs
\cite{wang2017safety,breeden2023compositions} and when an agent's constraints conflict with each
other \cite{xu2018sharing}, for instance
when collision avoidance and connectivity maintenance are considered
\cite{lindemann2020stl,capelli2020connectivity}. A local QP can be infeasible
even when the centralized QP is feasible. To address this issue, a relaxed variant \cite{wang2025rsdd} adds slack
variables. This keeps the local QPs feasible, but the original
constraints may no longer be satisfied. The recent work \cite{sah2026exact} employs
the feasibility margin of a local QP, the value of a convex program
that measures how far the QP is from infeasibility, and chooses the allocation that maximizes the
smallest margin.
However, the allocation is computed centrally by a linear program, and
the centralized optimum is not recovered in general.

We close this gap by developing a feasibility-preserving distributed allocation approach within a
constraint allocation framework that unifies both lines. The main contributions are summarized
as follows. First, we express feasibility as constraints on the allocation through the feasibility margins. Since these constraints have to hold during the negotiation
and not only in its limit, we enforce them by a logarithmic barrier, which gives the
feasibility-preserving allocation flow. Compared with the subgradient flow of \cite{tan2025violation}, it adds the barrier term,
which each agent computes from the dual multipliers of its margin program, so the implementation
requires only minor modifications. Second, we analyze the proposed flow. For a frozen state, we examine whether the flow can attain feasibility and optimality. In this case, it keeps every local QP strictly feasible
and converges to within a tunable gap of the centralized optimum, requiring only a strictly feasible initial allocation. For the closed loop, we examine whether feasibility
is retained while the state varies. We show that the continuous-time flow remains feasible for every positive gain under uniform strict
feasibility of the centralized QP, so the team is safe at all times. Finally, we validate the flow on a multi-robot reach--avoid task with
pairwise and collective constraints, heterogeneous input bounds and dense interactions. We compare
it with pre-allocation, the subgradient flow of \cite{tan2025violation}, and the centralized QP.

\section{Preliminaries and Problem Statement}\label{sec:setting}

In this section, we first introduce the system model and express safety as coupling
constraints on the inputs of the agents. We then recall the centralized CBF-QP and describe its distributed implementations. Finally, we state the problem.

\subsection{System Model and Safety Constraints}
Consider $N$ agents with control-affine dynamics
\begin{equation}\label{eq:dyn}
\dot{\mathbf{x}}_i=\mathbf{f}_i(\mathbf{x}_i)+\mathbf{g}_i(\mathbf{x}_i)\mathbf{u}_i,\qquad i\in\M=\{1,\dots,N\},
\end{equation}
where $\mathbf{x}_i\in\R^{n_i}$ is the state and $\mathbf{u}_i\in\Ubox{i}$ is the input. The
drift $\mathbf{f}_i:\R^{n_i}\to\R^{n_i}$ and the input matrix
$\mathbf{g}_i:\R^{n_i}\to\R^{n_i\times m}$ are locally Lipschitz. Let
$\mathbf{x}=(\mathbf{x}_1^\T,\dots,\mathbf{x}_N^\T)^\T\in\R^n$, $n=\sum_{i\in\M}n_i$, be the
joint state. The input set $\Ubox{i}\subset\R^m$ is nonempty, convex and compact.
Safety is specified by $L$ continuously differentiable barrier functions $h_\ell:\R^n\to\R$, $\ell\in\mathcal{L}=\{1,\dots,L\}$,
through the safe set
\begin{equation*}
\mathcal{C}=\bigcap_{\ell\in\mathcal{L}}\mathcal{C}_\ell,\qquad
\mathcal{C}_\ell=\{\mathbf{x}\in\R^n:h_\ell(\mathbf{x})\ge0\}.
\end{equation*}
Each $h_\ell$ depends only on the states of a participant set $V_\ell\subseteq\M$, i.e.\
$\nabla_{\mathbf{x}_i}h_\ell\equiv0$ for $i\notin V_\ell$. The set $\mathcal{C}_\ell$ is said to be \emph{forward
invariant} if $\mathbf{x}(0)\in\mathcal{C}_\ell$ implies $\mathbf{x}(t)\in\mathcal{C}_\ell$
for all $t\ge0$. The set of constraints enforced at a given time may change, which is considered in Section~\ref{sec:tv}.
A continuous function
$\kappa:\R\to\R$ is an extended class-$\mathcal{K}$ function if it is strictly
increasing and $\kappa(0)=0$ \cite{ames2017cbf}. Given an extended class-$\mathcal{K}$
function $\kappa_\ell$, define
\begin{equation}\label{eq:ac}
\begin{gathered}
\mathbf{a}_i^\ell(\mathbf{x})=-\mathbf{g}_i(\mathbf{x}_i)^\T\nabla_{\mathbf{x}_i}h_\ell(\mathbf{x}),\qquad i\in V_\ell,\\
c_\ell(\mathbf{x})=-\sum_{i\in V_\ell}(\nabla_{\mathbf{x}_i}h_\ell(\mathbf{x}))^\T\mathbf{f}_i(\mathbf{x}_i)-\kappa_\ell(h_\ell(\mathbf{x})).
\end{gathered}
\end{equation}
The following lemma gives conditions for the forward invariance of
$\mathcal{C}_\ell$ and $\mathcal{C}$. Each condition is an input-affine constraint on the
inputs of the participants.\footnote{Since all quantities below are evaluated at the current state, we omit
the argument $\mathbf{x}$ of $\mathbf{a}_i^\ell$ and $c_\ell$ for brevity.}

\begin{lemma}\label{lem:cbf}
Let $\mathbf{x}(t)$ be an absolutely continuous solution of \eqref{eq:dyn} with
$\mathbf{x}(0)\in\mathcal{C}_\ell$ along which
\begin{equation}\label{eq:gen}
\sum_{i\in V_\ell}\mathbf{a}_i^{\ell\T}\mathbf{u}_i+c_\ell\le0
\end{equation}
holds for almost all $t$. Then $\mathbf{x}(t)\in\mathcal{C}_\ell$ for all $t$. If this holds for
every $\ell\in\mathcal{L}$ and $\mathbf{x}(0)\in\mathcal{C}$, then $\mathbf{x}(t)\in\mathcal{C}$.
\end{lemma}
\begin{proof}
By \eqref{eq:dyn} and \eqref{eq:ac}, \eqref{eq:gen} is the CBF condition
$\dot h_\ell\ge-\kappa_\ell(h_\ell)$ along $\mathbf{x}(t)$ \cite{ames2017cbf}. Suppose
$h_\ell(\mathbf{x}(t_1))<0$ for some $t_1$, and let $t_0<t_1$ be the last time with
$h_\ell(\mathbf{x}(t_0))=0$. On $(t_0,t_1]$, $h_\ell<0$, so $\dot h_\ell\ge-\kappa_\ell(h_\ell)>0$
almost everywhere and $h_\ell(\mathbf{x}(t_1))>0$, a contradiction. The claim for $\mathcal{C}$
follows by intersection.
\end{proof}

\subsection{Centralized CBF-QP}
Let
\(
\mathbf{u}
=
(\mathbf{u}_1^\T,\dots,\mathbf{u}_N^\T)^\T
\in
\mathcal{U}
=
\Ubox{1}\times\cdots\times\Ubox{N}.
\)
Given the nominal inputs $\unom{i}$, $i\in\M$, the centralized CBF-QP
computes the admissible input closest to the nominal one while satisfying
all coupling constraints in \eqref{eq:gen}:
\begin{equation}\label{eq:central}
\begin{aligned}
J^\star(\mathbf{x})=\min_{\mathbf{u}\in\mathcal{U}}\ &\tfrac12\sum_{i\in\M}\norm{\mathbf{u}_i-\unom{i}}^2\\
\text{s.t.}\ &\left\{\begin{aligned}
&\textstyle\sum_{i\in V_1}\mathbf{a}_i^{1\T}\mathbf{u}_i+c_1\le0\\
&\qquad\vdots\\
&\textstyle\sum_{i\in V_L}\mathbf{a}_i^{L\T}\mathbf{u}_i+c_L\le0,
\end{aligned}\right.
\end{aligned}
\end{equation}
which is the multi-agent CBF-QP of \cite{wang2017safety,tan2025violation}.
The cost involves all agents, whereas constraint $\ell$ involves only $V_\ell$.
When \eqref{eq:central} is feasible, it has a unique solution $\mathbf{u}^\star(\mathbf{x})$,
since the cost is strictly convex and the constraints are affine on the convex and compact set
$\mathcal{U}$. Hence \eqref{eq:central} defines the feedback law
$\mathbf{u}=\mathbf{u}^\star(\mathbf{x})$, which satisfies \eqref{eq:gen} by construction, so every
solution of the closed loop stays in $\mathcal{C}$ by Lemma~\ref{lem:cbf}. The optimal value $J^\star(\mathbf{x})$ is the benchmark throughout the paper.

\subsection{Distributed CBF-QPs}
Solving \eqref{eq:central} requires a central node that knows the states and nominal inputs
of all agents, whereas agent $i$ knows only $\mathbf{x}_i$, $\unom{i}$ and the states of its
neighbors. A distributed implementation therefore allocates every coupling constraint
\eqref{eq:gen} among its participants while keeping the cost close to $J^\star$.

\subsubsection{The Constraint Allocation Framework}
The existing distributed methods can be summarized and unified in
one construction, which we call the \emph{constraint allocation framework}. Specifically, as in
constraint-coupled distributed optimization \cite{notarnicola2020relaxation,camisa2021primal}, each
coupling constraint is decomposed into local sufficient conditions, agent $i$ enforcing
\begin{equation}\label{eq:localcons}
\mathbf{a}_i^{\ell\T}\mathbf{u}_i+\theta_i^\ell\le0\qquad \text{for every } \ell\in\mathcal{L} \text{ with } i\in V_\ell,
\end{equation}
which involves only its own input. Here, the local shares
$\boldsymbol\theta^\ell=(\theta_i^\ell)_{i\in V_\ell}$ of the budget satisfy $\bone^\T\boldsymbol\theta^\ell=c_\ell$, so that
summing \eqref{eq:localcons} over $V_\ell$ yields \eqref{eq:gen}. We parameterize $\boldsymbol\theta^\ell$ as
\begin{equation}\label{eq:lens}
\boldsymbol\theta^\ell=\bar{\boldsymbol\theta}^\ell+\mathbf{W}_\ell \mathbf{y}^\ell,\qquad \bone^\T\bar{\boldsymbol\theta}^\ell=c_\ell,\qquad \bone^\T\mathbf{W}_\ell=\mathbf{0}^\T,
\end{equation}
where $\bar{\boldsymbol\theta}^\ell$ is a nominal partition of $c_\ell$, for instance an agent-wise split $c_i^\ell$ of $c_\ell$ or a weighted split
$\omega_i^\ell c_\ell$ \cite{wang2017safety,lindemann2020stl,tan2025violation}, and
$\mathbf{y}^\ell=(y_i^\ell)_{i\in V_\ell}$ is the allocation variable, with
$\mathbf{y}=(\mathbf{y}^\ell)_{\ell\in\mathcal{L}}$. Since $c_\ell$ depends on the state by
\eqref{eq:ac}, so do $\bar{\boldsymbol\theta}^\ell$ and $\boldsymbol\theta^\ell$, whereas
$\mathbf{y}^\ell$ is a free variable. The zero-sum map
$\mathbf{W}_\ell\in\R^{\abs{V_\ell}\times\abs{V_\ell}}$ redistributes the partition among the
participants without changing its sum. Hence every share consists of a pre-allocated part
$\bar\theta_i^\ell$ and an adjustable part, the $i$-th entry of $\mathbf{W}_\ell\mathbf{y}^\ell$.
Let $\mathcal{L}_i=\{\ell\in\mathcal{L}:i\in V_\ell\}$ be the constraints in which agent $i$
participates, assumed nonempty, and $\mathcal{N}_i^\ell\subseteq V_\ell$ its neighbors in the communication graph
among the participants of $\ell$. Throughout the paper, we assume the following of
$\mathbf{W}_\ell$.
\begin{assumption}\label{asm:W}
For every $\ell\in\mathcal{L}$, $\mathbf{W}_\ell\in\R^{\abs{V_\ell}\times\abs{V_\ell}}$ satisfies
$\operatorname{range}(\mathbf{W}_\ell)=\{\mathbf{v}:\bone^\T\mathbf{v}=0\}$. Moreover, the $i$-th
entries of $\mathbf{W}_\ell\mathbf{v}$ and of $\mathbf{W}_\ell^\T\mathbf{v}$ depend only on $v_i$
and on $v_j$, $j\in\mathcal{N}_i^\ell$.
\end{assumption}
The first property lets $\mathbf{y}^\ell$ express every partition of the budget in
\eqref{eq:lens}, and the second lets agent $i$ update its own entry of $\mathbf{y}^\ell$ from its
neighbors alone. The Laplacian of a connected undirected communication graph among the participants of
$\ell$ satisfies Assumption~\ref{asm:W}, as in \cite{tan2025violation}.

\subsubsection{Local QPs and Existing Methods}
The distributed implementation of \eqref{eq:central} consists of the local QPs
\begin{equation}\label{eq:localgen}
\hat J_i(\mathbf{y},\mathbf{x})=\min_{\mathbf{u}_i\in\Ubox{i}}\ \tfrac12\norm{\mathbf{u}_i-\unom{i}}^2
\quad\text{s.t.}\ \eqref{eq:localcons},
\end{equation}
solved by agent $i$, and we set $\hat J_i=+\infty$ if \eqref{eq:localgen} is infeasible. Agent $i$ obtains $\mathbf{u}_i$ and the Lagrange multipliers $\lambda_i^\ell\ge0$
of its constraints from the KKT conditions of \eqref{eq:localgen}. The local QP \eqref{eq:localgen} is
\emph{strictly feasible} if some $\mathbf{u}_i\in\Ubox{i}$ satisfies every constraint in
\eqref{eq:localcons} with strict inequality. When all local QPs are
feasible at $\mathbf{y}$, their
solutions satisfy \eqref{eq:localcons}, and summing over $V_\ell$ gives \eqref{eq:gen}, so the
stacked solutions are feasible for \eqref{eq:central} with cost equal to the sum of the local costs,
which is thus at least the minimum $J^\star$, that is,
\begin{equation}\label{eq:Jhat}
\hat J(\mathbf{y},\mathbf{x})=\sum_{i\in\M}\hat J_i(\mathbf{y},\mathbf{x})\ge J^\star(\mathbf{x}).
\end{equation}

Note that the constraints of \eqref{eq:localgen} contain the allocation variables
$\mathbf{y}^\ell$, $\ell\in\mathcal{L}_i$, through the shares \eqref{eq:lens}. In existing
methods, these variables are not decision variables but are either kept constant or prescribed
by an \emph{update law}, in which agent $i$ uses information from its neighbors.
Pre-allocation methods \cite{wang2017safety,lindemann2020stl} keep
$\mathbf{y}^\ell\equiv\mathbf{0}$ in \eqref{eq:lens}. Adaptive
allocation methods
\cite{tan2025violation,liu2026violation,decarli2024connectivity,mestres2024safe,cheng2026timevarying}
instead adjust $\mathbf{y}^\ell$ online to decrease the cost $\hat J$ in \eqref{eq:Jhat}, for
instance by its subgradient flow \cite{tan2025violation,liu2026violation}, which the following lemma gives in terms of the multipliers of the local QPs
\eqref{eq:localgen}.
\begin{lemma}\label{lem:cost}
Let Assumption~\ref{asm:W} hold. Then (i)~$\hat J(\cdot,\mathbf{x})$ is convex.
(ii)~Wherever every local QP is strictly feasible, the subgradient flow of $\hat J$
can be written as
\begin{equation}\label{eq:yflow}
\dot{\mathbf{y}}^\ell=-k\,\mathbf{W}_\ell^\T\boldsymbol\lambda^\ell,\qquad k>0,
\end{equation}
where $\boldsymbol\lambda^\ell=(\lambda_i^\ell)_{i\in V_\ell}$ collects the entries for constraint $\ell$ of optimal Lagrange multiplier vectors of the local QPs \eqref{eq:localgen}.
(iii)~If \eqref{eq:central} is feasible, there is an allocation $\mathbf{y}^\star$ with
$\hat J(\mathbf{y}^\star,\mathbf{x})=J^\star(\mathbf{x})$.
\end{lemma}
\begin{proof}
(i)~$\hat J_i$ is the optimal value of a convex program whose constraints depend
affinely on the shares $\theta_i^\ell$, which are affine in $\mathbf{y}$. Hence
$\hat J_i$, and with it $\hat J$, is convex in $\mathbf{y}$.
(ii)~If \eqref{eq:localgen} is strictly feasible, the subdifferential of $\hat J_i$ with
respect to its shares $(\theta_i^\ell)_{\ell\in\mathcal{L}_i}$ is the set of optimal
Lagrange multiplier vectors $(\lambda_i^\ell)_{\ell\in\mathcal{L}_i}$
\cite[Thm.~29.1]{rockafellar1970}. By \eqref{eq:lens}, $\theta_i^\ell$ is the $i$-th entry
of $\bar{\boldsymbol\theta}^\ell+\mathbf{W}_\ell\mathbf{y}^\ell$, so a subgradient
$\lambda_i^\ell$ with respect to $\theta_i^\ell$ becomes
$\mathbf{W}_\ell^\T(\lambda_i^\ell\mathbf{e}_i^\ell)$ with respect to $\mathbf{y}^\ell$,
where $\mathbf{e}_i^\ell\in\R^{\abs{V_\ell}}$ is the canonical basis vector of agent $i$.
Since every $\hat J_i$ is finite near such an allocation, the subdifferential of the sum
is the sum of the subdifferentials \cite[Thm.~23.8]{rockafellar1970}, and summing over
$i\in V_\ell$ gives the blocks $\mathbf{W}_\ell^\T\boldsymbol\lambda^\ell$ of
\eqref{eq:yflow} \cite[Props.~3 and~6]{tan2025violation}.
(iii)~Let $r_\ell=\sum_{i\in V_\ell}\mathbf{a}_i^{\ell\T}\mathbf{u}_i^\star+c_\ell\le0$
be the residuals of $\mathbf{u}^\star$. The shares
$\theta_i^\ell=-\mathbf{a}_i^{\ell\T}\mathbf{u}_i^\star+r_\ell/\abs{V_\ell}$ sum to
$c_\ell$, so by Assumption~\ref{asm:W} they can be written as \eqref{eq:lens} for some
$\mathbf{y}^\star$, at which $\mathbf{u}_i^\star$ satisfies \eqref{eq:localcons} and is thus
feasible for \eqref{eq:localgen}. Hence $\hat J(\mathbf{y}^\star,\mathbf{x})$ is at most the
cost $J^\star(\mathbf{x})$ of $\mathbf{u}^\star$, and \eqref{eq:Jhat} gives equality.
\end{proof}
Under the flow \eqref{eq:yflow} and the assumptions of \cite[Thm.~2]{tan2025violation}, $\mathbf{y}$ converges to the set of allocations at which
\eqref{eq:Jhat} holds with equality. Hence the distributed
implementation \eqref{eq:localgen}, with $\mathbf{y}$ updated by \eqref{eq:yflow}, recovers the
optimal value of the centralized QP \eqref{eq:central} in the limit. We call this property
\emph{optimality}.

\subsection{Problem Statement}
In the distributed implementation \eqref{eq:localgen}, safety follows from the feasibility of
every local QP, which depends on the allocation $\mathbf{y}$. However, the update law
\eqref{eq:yflow} is designed for optimality only. Feasibility is simply assumed, and the effect of
$\mathbf{y}$ on it is not considered \cite[Asm.~3]{tan2025violation}. In fact, this assumption does not hold in some situations, for instance under bounded inputs or 
conflicting constraints. The following example illustrates the case of bounded inputs.

\begin{example}\label{ex:gap}
Consider two agents $i,j$ with scalar inputs $u_i,u_j\in[-\bar u,\bar u]$ and one coupling
constraint \eqref{eq:gen} with $a_i^\ell=a_j^\ell=1$, that is, $u_i+u_j+c_\ell\le0$. By \eqref{eq:lens}, $\theta_i^\ell+\theta_j^\ell=c_\ell$.
The local constraint $u_i+\theta_i^\ell\le0$ admits some $u_i\ge-\bar u$ if and only if
$\theta_i^\ell\le\bar u$, and likewise for agent $j$. Hence both local QPs are feasible if and
only if
\begin{equation}\label{eq:exgap}
c_\ell-\bar u\le\theta_i^\ell\le\bar u.
\end{equation}
This interval is nonempty exactly when \eqref{eq:central} is feasible. Moreover, the update law \eqref{eq:yflow} adjusts $\mathbf{y}^\ell$ and, through \eqref{eq:lens},
decreases $\theta_i^\ell$ whenever $\lambda_i^\ell>\lambda_j^\ell$, regardless of
\eqref{eq:exgap}. It can thus drive $\theta_i^\ell$ to the bound $c_\ell-\bar u$, beyond which the local QP of
agent $j$ is infeasible although \eqref{eq:central} is feasible.
\end{example}

As illustrated by Example~\ref{ex:gap}, the feasibility of the local QPs depends on the
allocation $\mathbf{y}$, which the methods above do not address. The goal of this
paper is an update law for $\mathbf{y}$ that takes both feasibility and optimality into account.
The formal statement is as follows.

\begin{problem}\label{prob:main}
Suppose that the centralized QP \eqref{eq:central} is feasible for every
$\mathbf{x}\in\mathcal{C}$ and that every local QP \eqref{eq:localgen} is feasible at the
initial allocation $\mathbf{y}(0)$, but not necessarily at every $\mathbf{y}$. Design an update law for $\mathbf{y}$, in which each agent
uses only its own information and that of its neighbors, such that the following hold.
(i)~\emph{Feasibility}: every local QP is feasible for all $t\ge0$. Then \eqref{eq:gen} holds,
and $\mathcal{C}$ is forward invariant, so the team is safe at all times.
(ii)~\emph{Optimality}: $\mathbf{y}(t)$ converges to the set of allocations at which
\eqref{eq:Jhat} holds with equality.
\end{problem}

\section{Feasibility-Preserving Allocation}\label{sec:edgeshares}

In this section, we quantify the local feasibility of each agent by a margin and characterize
the set of allocations on which every local QP \eqref{eq:localgen} is feasible. We then present
the feasibility-preserving allocation flow, which keeps the
allocation in this set. Finally, we analyze its feasibility and optimality for a frozen state.

\subsection{Feasibility Margins and the Feasible-Allocation Set}\label{sec:margins}
Safety in Problem~\ref{prob:main} follows from local feasibility of the QPs
\eqref{eq:localgen}. At a given state, their feasibility is decided by the allocated shares
$\theta_i^\ell$. To quantify how close an allocation is to infeasibility, we define the feasibility margin of
agent $i$ as the value of the convex program
\begin{equation}\label{eq:lp}
\begin{alignedat}{2}
\margin{i}(\mathbf{y},\mathbf{x})={}&\begin{array}[t]{@{}l@{}}\min\\[1pt]\scriptstyle\mathbf{u}_i\in\Ubox{i},\,\delta\in\R\end{array}\quad&&\delta\\
&\text{s.t.}\quad&&\mathbf{a}_i^{\ell\T}\mathbf{u}_i+\theta_i^\ell\le\delta,\quad\ell\in\mathcal{L}_i.
\end{alignedat}
\end{equation}
The program \eqref{eq:lp} has a solution for every allocation, since $\delta$ is free and
$\Ubox{i}$ is compact, and it is a linear program when $\Ubox{i}$ is a polytope, for instance
under box input bounds.
In \eqref{eq:lp}, all constraints \eqref{eq:localcons} of agent $i$ are shifted by the same
amount $\delta$, and $\margin{i}$ is the smallest shift for which some $\mathbf{u}_i\in\Ubox{i}$
satisfies all of them.
Hence $-\margin{i}$ is the largest amount by which all of them can be tightened at once without
losing feasibility. Under this definition, $\margin{i}\le0$ characterizes feasibility of the
local QP \eqref{eq:localgen} and $\margin{i}<0$ its strict feasibility, that is, Slater's condition
\cite[Sec.~5.2.3]{boyd2004convex}.

By \eqref{eq:lens} and \eqref{eq:lp}, the margin $\margin{i}$ of every agent is a function of
the allocation $\mathbf{y}$, and keeping every local QP feasible amounts to
choosing $\mathbf{y}$ with all margins nonpositive. Shifting $\mathbf{y}^\ell$ along the kernel of
$\mathbf{W}_\ell$ leaves $\boldsymbol\theta^\ell$ unchanged by \eqref{eq:lens}, so we take
$\mathbf{y}^\ell\in\mathcal{R}_\ell=\operatorname{range}(\mathbf{W}_\ell^\T)$, the orthogonal
complement of this kernel, on which $\mathbf{y}^\ell\mapsto\mathbf{W}_\ell\mathbf{y}^\ell$ is injective. We write
$\mathcal{R}=\prod_{\ell\in\mathcal{L}}\mathcal{R}_\ell$, which the update laws considered here leave
invariant. The allocations in $\mathcal{R}$ on which every local QP is feasible, respectively
strictly feasible, form the sets
\begin{equation}\label{eq:Y}
\begin{gathered}
\Y(\mathbf{x})=\{\mathbf{y}\in\mathcal{R}:\margin{i}(\mathbf{y},\mathbf{x})\le0\ \ \forall i\in\M\},\\
\Yint(\mathbf{x})=\{\mathbf{y}\in\mathcal{R}:\margin{i}(\mathbf{y},\mathbf{x})<0\ \ \forall i\in\M\}.
\end{gathered}
\end{equation}
Under this formulation, feasibility is characterized as follows: \emph{every local QP is feasible at all times if and only if $\mathbf{y}$ stays
in $\Y(\mathbf{x})$ at all times.}
The following result gives the properties of the margins and of these sets that we use.

\begin{proposition}[Structure of the margin and of $\Y$]\label{prop:structure}
Let Assumption~\ref{asm:W} hold.
(i)~$\margin{i}(\cdot,\mathbf{x})$ is finite and convex on $\mathcal{R}$. Its
subdifferential at $\mathbf{y}$ is the set of vectors with blocks
$\mathbf{W}_\ell^\T(\nu_i^\ell\mathbf{e}_i^\ell)$, $\ell\in\mathcal{L}_i$, and zero
blocks otherwise, where $(\nu_i^\ell)_{\ell\in\mathcal{L}_i}$ ranges over the optimal
Lagrange multiplier vectors of \eqref{eq:lp}, which satisfy $\nu_i^\ell\ge0$ and
$\sum_{\ell\in\mathcal{L}_i}\nu_i^\ell=1$, and $\mathbf{e}_i^\ell\in\R^{\abs{V_\ell}}$ is the
canonical basis vector of agent $i$.
(ii)~$\Y(\mathbf{x})$ is convex and compact.
(iii)~$\Y(\mathbf{x})\ne\emptyset$ if and only if \eqref{eq:central} is feasible, and
$\Yint(\mathbf{x})\ne\emptyset$ if and only if some $\mathbf{u}\in\mathcal{U}$ satisfies
every coupling constraint \eqref{eq:gen} strictly. Moreover, if $\mathbf{u}\in\mathcal{U}$
has residuals $r_\ell=\sum_{i\in V_\ell}\mathbf{a}_i^{\ell\T}\mathbf{u}_i+c_\ell\le0$, then
some $\mathbf{y}\in\Y(\mathbf{x})$ satisfies
$\margin{i}(\mathbf{y},\mathbf{x})\le\max_{\ell\in\mathcal{L}_i}r_\ell/\abs{V_\ell}$ for every $i$.
\end{proposition}

\begin{proof}
(i)~Write $\margin{i}=\varphi_i(\boldsymbol\theta_i)$ with
$\boldsymbol\theta_i=(\theta_i^\ell)_{\ell\in\mathcal{L}_i}$, so that
$\varphi_i(\boldsymbol\theta_i)=\min_{\mathbf{u}_i\in\Ubox{i}}\max_{\ell\in\mathcal{L}_i}
(\mathbf{a}_i^{\ell\T}\mathbf{u}_i+\theta_i^\ell)$. Since $\Ubox{i}$ is nonempty and
compact, $\varphi_i$ is finite, and it is convex as the optimal value of a convex program in
its right-hand side \cite[Sec.~5.6.1]{boyd2004convex}. Program
\eqref{eq:lp} is strictly feasible for large $\delta$, so $\partial \varphi_i$ is the set of
its optimal Lagrange multiplier vectors \cite[Thm.~29.1]{rockafellar1970}, which
satisfy $\nu_i^\ell\ge0$ and, by stationarity in $\delta$,
$\sum_{\ell\in\mathcal{L}_i}\nu_i^\ell=1$. By \eqref{eq:lens}, $\theta_i^\ell$ is the
$i$-th entry of $\bar{\boldsymbol\theta}^\ell+\mathbf{W}_\ell\mathbf{y}^\ell$, which is
affine in $\mathbf{y}$, so $\margin{i}(\cdot,\mathbf{x})$ is finite and convex and the
chain rule \cite[Thm.~23.9]{rockafellar1970} gives the stated blocks.
(ii)~Convexity and closedness follow from (i). Moreover, $\margin{i}\le0$ gives
$\theta_i^\ell\le-\mathbf{a}_i^{\ell\T}\mathbf{u}_i$ for some $\mathbf{u}_i\in\Ubox{i}$,
which bounds every $\theta_i^\ell$ from above, and with
$\bone^\T\boldsymbol\theta^\ell=c_\ell$ bounds $\boldsymbol\theta^\ell$, and hence
$\mathbf{y}^\ell$ by injectivity on $\mathcal{R}_\ell$.
(iii)~Let $\mathbf{u}\in\mathcal{U}$ have residuals $r_\ell\le0$. The construction in
the proof of Lemma~\ref{lem:cost}(iii), applied to $\mathbf{u}$, gives
$\mathbf{y}\in\mathcal{R}$ at which $\mathbf{u}_i$ satisfies
$\mathbf{a}_i^{\ell\T}\mathbf{u}_i+\theta_i^\ell=r_\ell/\abs{V_\ell}$ for every
$\ell\in\mathcal{L}_i$. Hence
$\margin{i}(\mathbf{y},\mathbf{x})\le\max_{\ell\in\mathcal{L}_i}r_\ell/\abs{V_\ell}\le0$,
with strict inequality if every $r_\ell<0$. Conversely, if
$\mathbf{y}\in\Y(\mathbf{x})$, some $\mathbf{u}_i\in\Ubox{i}$ satisfies
\eqref{eq:localcons} for every $i$, and summing over $V_\ell$ gives \eqref{eq:gen}, so
\eqref{eq:central} is feasible. If $\mathbf{y}\in\Yint(\mathbf{x})$, the same argument
with strict inequalities gives \eqref{eq:gen} strictly.
\end{proof}

\subsection{Feasibility-Preserving Allocation}
For Problem~\ref{prob:main}, \emph{feasibility} requires $\mathbf{y}\in\Y(\mathbf{x})$. Within
this set, we choose $\mathbf{y}$ to make the cost $\hat J$ in \eqref{eq:Jhat} as small as
possible, as \eqref{eq:yflow} does. This is the optimal allocation problem
$\min_{\mathbf{y}\in\Y(\mathbf{x})}\hat J(\mathbf{y},\mathbf{x})$, which by \eqref{eq:Y} is
equivalent to
\begin{equation}\label{eq:P}
\min_{\mathbf{y}\in\mathcal{R}}\ \hat J(\mathbf{y},\mathbf{x})\quad\text{s.t.}\ \margin{i}(\mathbf{y},\mathbf{x})\le0,\quad i\in\M.
\end{equation}
Compared with the unconstrained problem $\min_{\mathbf{y}\in\mathcal{R}}\hat J(\mathbf{y},\mathbf{x})$
of \cite{tan2025violation}, whose subgradient flow is \eqref{eq:yflow} and for which $\Y(\mathbf{x})=\mathcal{R}$, problem \eqref{eq:P} adds the constraints
$\margin{i}\le0$. A natural update law for \eqref{eq:P} is the primal-dual flow of its Lagrangian
$\hat J+\sum_{i\in\M}\mu_i\margin{i}$ \cite{feijer2010primaldual}, in which the multiplier $\mu_i\ge0$ of constraint $i$ grows
only once $\margin{i}>0$. The constraint thus acts only after it has been violated and is
guaranteed only at the equilibrium. However, since $\mathbf{y}(t)$ is applied at every instant, feasibility must be preserved throughout the negotiation, as
in anytime optimization algorithms
\cite{cherukuri2015dispatch,mestres2023anytime,allibhoy2024safegradient}. We
therefore adopt an interior-point approach \cite[Ch.~11]{boyd2004convex}, which replaces the constraints by a logarithmic
barrier, and consider
\begin{equation}\label{eq:Prho}
\min_{\mathbf{y}\in\mathcal{R}}\ F(\mathbf{y},\mathbf{x}),\qquad
F(\mathbf{y},\mathbf{x})=
\hat J(\mathbf{y},\mathbf{x})+\rho\,\Psi(\mathbf{y},\mathbf{x}),
\end{equation}
where $\Psi=-\sum_{i\in\M}\log(-\margin{i})$ is the logarithmic barrier
and $\rho>0$ its weight. The subgradient flow of \eqref{eq:Prho} is the primal-dual flow
of \eqref{eq:P} with $\mu_i$ replaced by $\rho/(-\margin{i})$, which grows without bound as
$\margin{i}\to0$ and thus acts before a violation. Since the objective of \eqref{eq:Prho} is
$+\infty$ on the boundary of $\Y(\mathbf{x})$ and does not increase along the flow, the
boundary is never reached, as we show in Section~\ref{sec:feasibility}.
The following lemma gives its explicit form, which we call the \emph{feasibility-preserving
allocation flow}.
\begin{lemma}\label{lem:flow}
Let Assumption~\ref{asm:W} hold. On $\Yint(\mathbf{x})$, the subgradient flow of
\eqref{eq:Prho} is
\begin{equation}\label{eq:flow}
\dot{\mathbf{y}}^\ell=-k\,\mathbf{W}_\ell^\T\big(\boldsymbol\lambda^\ell+\rho\,\boldsymbol\beta^\ell\big),
\qquad \beta_i^\ell=-\frac{\nu_i^\ell}{\margin{i}},
\end{equation}
with gain $k>0$ and $\boldsymbol\beta^\ell=(\beta_i^\ell)_{i\in V_\ell}$.
\end{lemma}
\begin{proof}
On $\Yint(\mathbf{x})$, $\partial\hat J$ and $\partial\margin{i}$ have the blocks
$\mathbf{W}_\ell^\T\boldsymbol\lambda^\ell$ and $\mathbf{W}_\ell^\T(\nu_i^\ell\mathbf{e}_i^\ell)$ by
Lemma~\ref{lem:cost}, Proposition~\ref{prop:structure}(i) and Slater's condition for
\eqref{eq:lp} \cite[Thm.~29.1]{rockafellar1970}.
The function $s\mapsto-\log(-s)$ is convex and increasing on $(-\infty,0)$ with derivative $-1/s$,
so the subdifferential of $-\log(-\margin{i})$ at $\mathbf{y}\in\Yint(\mathbf{x})$ is
$-\partial\margin{i}/\margin{i}$ by the chain rule, with blocks
$\mathbf{W}_\ell^\T(\beta_i^\ell\mathbf{e}_i^\ell)$. Since $\hat J$ and $\Psi$ are finite and convex
on the open set $\Yint(\mathbf{x})$, the subdifferential of their sum is the sum of their subdifferentials
\cite[Thm.~23.8]{rockafellar1970}, and summation over $i\in V_\ell$ gives \eqref{eq:flow}.
\end{proof}

The right-hand side of \eqref{eq:flow} lies in $\mathcal{R}$, so $\mathbf{y}(t)\in\mathcal{R}$ for all $t$.
Algorithm~\ref{alg:flow} summarizes the steps of agent $i$. By Assumption~\ref{asm:W}, Step~8
requires only its own $p_i^\ell$ and the $p_j^\ell$ of its neighbors, with $w_{ji}^\ell$ the $(j,i)$ entry of $\mathbf{W}_\ell$, and the share $\theta_i^\ell$
in Step~3 requires only their $y_j^\ell$. Hence agent $i$ exchanges two scalars per constraint and
neighbor, and its computation and communication per control step do not grow with $N$ when
$\abs{\mathcal{L}_i}$ and $\abs{\mathcal{N}_i^\ell}$ are bounded independently of $N$.

\begin{algorithm}[t]
\caption{Feasibility-preserving allocation, agent $i$}
\label{alg:flow}
\small\begin{algorithmic}[1]
\Require $\mathbf{y}(0)\in\Yint(\mathbf{x}(0))$, $k>0$, $\rho>0$
\For{each control step}
\State Measure $\mathbf{x}_i$, exchange $\mathbf{x}_i$ and $y_i^\ell$ with $j\in\mathcal{N}_i^\ell$, and evaluate $\mathbf{a}_i^\ell$, $\bar\theta_i^\ell$, $\unom{i}$
\State Form the shares $\theta_i^\ell=\bar\theta_i^\ell+(\mathbf{W}_\ell\mathbf{y}^\ell)_i$, $\ell\in\mathcal{L}_i$, by \eqref{eq:lens}
\State Solve the local QP \eqref{eq:localgen}, whose KKT conditions give $\mathbf{u}_i$ and $\lambda_i^\ell$, $\ell\in\mathcal{L}_i$
\State Solve the margin program \eqref{eq:lp}, whose KKT conditions give $\margin{i}$ and $\nu_i^\ell$, $\ell\in\mathcal{L}_i$
\State Set $\beta_i^\ell=-\nu_i^\ell/\margin{i}$ and $p_i^\ell=\lambda_i^\ell+\rho\,\beta_i^\ell$, $\ell\in\mathcal{L}_i$
\State Exchange $p_i^\ell$ with $j\in\mathcal{N}_i^\ell$
\State Integrate $\dot y_i^\ell=-k\sum_{j\in\mathcal{N}_i^\ell\cup\{i\}}w_{ji}^\ell\,p_j^\ell$, $\ell\in\mathcal{L}_i$, the $i$-th entry of \eqref{eq:flow}
\State Apply $\mathbf{u}_i$ to \eqref{eq:dyn}
\EndFor
\end{algorithmic}
\end{algorithm}

\subsection{Analysis for a Frozen State}\label{sec:feasibility}
In this subsection, we analyze the feasibility and optimality properties of the flow
\eqref{eq:flow} for a fixed state $\mathbf{x}$, for which the feasible allocation set
$\Y(\mathbf{x})$ and the solution $\mathbf{y}_\rho(\mathbf{x})$ of \eqref{eq:Prho} are time
invariant. We show that \eqref{eq:flow} preserves strict feasibility for any gain $k>0$ and
converges to a solution whose cost differs from $J^\star$ by at most $N\rho$. In the closed
loop, the state moves before the flow converges, and this case is analyzed in
Section~\ref{sec:tv}.

\begin{theorem}[Feasibility for a frozen state]\label{thm:main}
Let Assumption~\ref{asm:W} hold, fix $\mathbf{x}$ and let $\mathbf{y}(0)\in\Yint(\mathbf{x})$. Then
\eqref{eq:flow} has a unique Carath\'eodory solution $\mathbf{y}(t)$ on $[0,\infty)$, and
$\mathbf{y}(t)\in\Yint(\mathbf{x})$ for all $t\ge0$.
\end{theorem}

\begin{proof}
Set $\Psi=+\infty$ outside $\Yint(\mathbf{x})$, so that $F=\hat J+\rho\Psi$ is an
extended-valued function on $\mathcal{R}$, finite exactly on $\Yint(\mathbf{x})$, which
contains $\mathbf{y}(0)$. It is convex, since $\hat J$ is convex by
Lemma~\ref{lem:cost}, each $\margin{i}$ is convex by
Proposition~\ref{prop:structure}(i), and $-\log(-\cdot)$ is convex and increasing on
$(-\infty,0)$. Let $\bar M$ bound $-\margin{j}$ on the compact set $\Y(\mathbf{x})$ for
all $j$. Since $\hat J\ge0$, every $\mathbf{y}\in\Yint(\mathbf{x})$ satisfies
\begin{equation}\label{eq:Flower}
F(\mathbf{y},\mathbf{x})\ge\rho\log\frac{1}{-\margin{i}(\mathbf{y},\mathbf{x})}
-\rho(N-1)\log\bar M\qquad\forall i\in\M,
\end{equation}
so $F\to+\infty$ at the boundary of $\Yint(\mathbf{x})$. As $F$ is continuous on the
open convex set $\Yint(\mathbf{x})$ \cite[Thm.~10.1]{rockafellar1970}, it is lower
semicontinuous on $\mathcal{R}$. Hence $\partial F$ is maximal monotone, with domain
$\Yint(\mathbf{x})$, and by Lemma~\ref{lem:flow}, \eqref{eq:flow} is the inclusion
$\dot{\mathbf{y}}\in-k\,\partial F(\mathbf{y})$. It has a unique Carath\'eodory solution
on $[0,\infty)$, along which $F$ is nonincreasing
\cite[Ch.~3]{aubin1984differential}. Since
$F(\mathbf{y}(t),\mathbf{x})\le F(\mathbf{y}(0),\mathbf{x})<\infty$ and $F$ is finite only
on $\Yint(\mathbf{x})$, the solution stays in $\Yint(\mathbf{x})$.
\end{proof}

\begin{theorem}[Optimality for a frozen state]\label{thm:opt}
Let the hypotheses of Theorem~\ref{thm:main} hold.
(i)~$\mathbf{y}(t)$ converges to a solution $\mathbf{y}_\rho$ of \eqref{eq:Prho}.
(ii)~Every solution $\mathbf{y}_\rho$ of \eqref{eq:Prho} satisfies
\begin{equation}\label{eq:gap}
0 \leq \hat J(\mathbf{y}_\rho,\mathbf{x})-J^\star(\mathbf{x})\le N\rho.
\end{equation}
\end{theorem}
\begin{proof}
Let $F$ be as in the proof of Theorem~\ref{thm:main}, and write $F(\mathbf{y})$ for
$F(\mathbf{y},\mathbf{x})$.
(i)~Let $\mathcal{S}_\rho$ denote the set of solutions of \eqref{eq:Prho}. It is nonempty, since
the sublevel sets of $F$ are compact. For $\bar{\mathbf{y}}\in\mathcal{S}_\rho$, convexity gives
$\tfrac{\mathrm{d}}{\mathrm{d}t}\tfrac12\norm{\mathbf{y}-\bar{\mathbf{y}}}^2
\le-k(F(\mathbf{y})-F(\bar{\mathbf{y}}))\le0$ for almost all $t$. Hence
$\norm{\mathbf{y}(t)-\bar{\mathbf{y}}}$ is nonincreasing and
$\int_0^\infty(F(\mathbf{y}(t))-F(\bar{\mathbf{y}}))\,\mathrm{d}t<\infty$. Since
$F(\mathbf{y}(t))$ is nonincreasing, it converges to $F(\bar{\mathbf{y}})$. The
solution is bounded, so it has a limit point, which lies in $\mathcal{S}_\rho$ by lower
semicontinuity of $F$. Taking $\bar{\mathbf{y}}$ to be this limit point, the distance
to it is nonincreasing and has zero as a limit point, so $\mathbf{y}(t)$ converges to it.
(ii)~The lower bound is \eqref{eq:Jhat}. For the upper bound, let
$\mu_i=\rho/(-\margin{i}(\mathbf{y}_\rho,\mathbf{x}))>0$. By Lemma~\ref{lem:flow},
optimality of $\mathbf{y}_\rho$ gives
$\mathbf{0}\in\partial\hat J(\mathbf{y}_\rho)+\sum_{i\in\M}\mu_i\,\partial\margin{i}(\mathbf{y}_\rho)$,
so $\mathbf{y}_\rho$ minimizes the convex function $\hat J+\sum_{i\in\M}\mu_i\margin{i}$.
Hence, for every $\mathbf{y}\in\Y(\mathbf{x})$,
\begin{equation*}
\begin{aligned}
\hat J(\mathbf{y})
&\ge\hat J(\mathbf{y})+\sum_{i\in\M}\mu_i\margin{i}(\mathbf{y})\\
&\ge\hat J(\mathbf{y}_\rho)+\sum_{i\in\M}\mu_i\margin{i}(\mathbf{y}_\rho) =\hat J(\mathbf{y}_\rho)-N\rho,
\end{aligned}
\end{equation*}
where the first step uses $\margin{i}(\mathbf{y})\le0$ and the last
$\mu_i\margin{i}(\mathbf{y}_\rho)=-\rho$. Taking
$\mathbf{y}=\mathbf{y}^\star\in\mathcal{R}$ from Lemma~\ref{lem:cost}(iii) gives \eqref{eq:gap}.
\end{proof}

Hence, for a frozen state, Theorems~\ref{thm:main} and~\ref{thm:opt} meet requirement (i) of
Problem~\ref{prob:main}, and requirement (ii) up to a gap that $\rho\le\varepsilon/N$ keeps below
any prescribed $\varepsilon>0$. The bound \eqref{eq:gap} is that of the logarithmic barrier method
with $N$ constraints \cite[Sec.~11.2.2]{boyd2004convex}. It is the price for requiring
only one strictly feasible allocation, whereas \eqref{eq:yflow} assumes feasibility for every allocation.

\section{Analysis for a Time-Varying State}\label{sec:tv}
In this section, we establish the feasibility of the flow \eqref{eq:flow} for a time-varying
state, whereas its optimality is left open, as is the case for the flow \eqref{eq:yflow} of
\cite{tan2025violation}. Specifically, in the closed loop, the state
$\mathbf{x}(t)$ evolves, so both $\Y(\mathbf{x}(t))$ and $\mathbf{y}_\rho(\mathbf{x}(t))$ are time varying.
Moreover, the set of enforced constraints may change with time, for instance when two agents
enter or leave each other's sensing range. We show that, for any gain $k>0$, the allocation remains strictly feasible with a uniform
positive margin from the boundary of $\Y(\mathbf{x}(t))$. The optimality gap is evaluated
numerically in Section~\ref{sec:sims}.

To establish feasibility, we first define a solution of \eqref{eq:flow} when the set of
enforced constraints changes with time.
Let $\mathcal L(t)\subseteq\mathcal L$ be the set of constraints active at time $t$ and
$\mathcal L_i(t)=\{\ell\in\mathcal L(t):i\in V_\ell\}$, assumed nonempty. A constraint is inactive only where $h_\ell\ge0$. Since only the active constraints enter
\eqref{eq:flow} at time $t$, this differential equation changes whenever a constraint is added to
or removed from $\mathcal L(t)$.
Accordingly, a solution of \eqref{eq:flow} is a Carath\'eodory solution on every interval
between two switching instants.
Since feasibility requires such a solution to remain in $\Yint(\mathbf{x}(t))$ for all $t\ge0$,
while this set changes with the state and with the active constraints, we make the following
assumption.

\begin{assumption}\label{asm:tv}
(A1)~There is $\underline r>0$ such that, at every $t$, some $\mathbf{u}\in\mathcal{U}$ satisfies
$\sum_{i\in V_\ell}\mathbf{a}_i^{\ell\T}\mathbf{u}_i+c_\ell\le-\underline r$ for all $\ell\in\mathcal{L}(t)$. (A2)~$t\mapsto(\mathbf{a}_i^\ell,\bar\theta_i^\ell,\unom{i})(\mathbf{x}(t))$ is bounded and Lipschitz
with constant $D$. (A3)~Constraints are added or removed one at a time, at instants at least
$T_d>0$ apart. An added constraint $\ell$ starts from the nominal partition
$\bar{\boldsymbol\theta}^\ell$, that is, with $\mathbf{y}^\ell=\mathbf{0}$ in \eqref{eq:lens}. At a switching instant, the constraint $\ell$ that is added or removed satisfies $\mathbf{a}_i^{\ell\T}\mathbf{u}_i+\bar\theta_i^\ell\le-\underline s$ for
all $\mathbf{u}_i\in\Ubox{i}$, $i\in V_\ell$, with $\underline s>0$.
\end{assumption}
These conditions concern the set $\Y(\mathbf{x}(t))$. Condition (A1) ensures that it always has a
sufficiently large interior. Condition (A2) bounds the rate at which it varies with the state.
Condition (A3) limits its abrupt change when $\mathcal L(t)$ switches.

\begin{remark}\label{rem:asm}
Condition (A1) requires \eqref{eq:central} to be strictly feasible with a slack $\underline r$ that
does not depend on $t$. By Proposition~\ref{prop:structure}(iii), $\Y(\mathbf{x}(t))$ then contains
an allocation with margins bounded away from zero at every $t$. Under (A2), the constraints of
\eqref{eq:lp} change at a bounded rate on the bounded set $\Ubox{i}$ for a fixed allocation, and so
does the margin, which is their smallest shift $\delta$. Hence $\Y(\mathbf{x}(t))$ in \eqref{eq:Y}
varies at a bounded rate. Under (A3), an added constraint has slack $\underline s$ at the nominal partition, from which it
starts, so the allocation remains in the interior of $\Y(\mathbf{x}(t))$ after the switch. For a pairwise constraint, activation at a sensing range sufficiently larger than the
safety distance provides the slack $\underline s$, and hysteresis separates its own switches by a
dwell time.
\end{remark}

\begin{theorem}[Feasibility for a time-varying state]\label{thm:tv}
Let $\mathbf{x}:[0,\infty)\to\R^n$ be a state trajectory along which Assumptions~\ref{asm:W} and~\ref{asm:tv} hold, let $k>0$ and let $\mathbf{y}(0)\in\Yint(\mathbf{x}(0))$.
There exists $\underline m>0$ such that \eqref{eq:flow} has a
solution on $[0,\infty)$ along which
$-\margin{i}(\mathbf{y}(t),\mathbf{x}(t))\ge\underline m$ for all $i\in\M$ and $t\ge0$.
\end{theorem}
\begin{proof}
Section~\ref{sec:steps} explains the proof in three steps. The supporting propositions and
lemmas are stated in Section~\ref{sec:statements} and proved in
Section~\ref{sec:propproofs} and Appendix~\ref{app:lemmas}.
\end{proof}

The bound $-\margin{i}(\mathbf{y}(t),\mathbf{x}(t))\ge\underline m>0$ means that every
local QP \eqref{eq:localgen} is strictly feasible for all $t\ge0$. Hence Theorem~\ref{thm:tv}
meets requirement (i) of Problem~\ref{prob:main} under Assumption~\ref{asm:tv}.

\subsection{The Three Steps of the Proof}\label{sec:steps}
The three steps are as follows. First, we state the goal of the proof, a positive lower bound on
the smallest margin along the flow \eqref{eq:flow}. Second, we derive this bound from a bound on
an energy function, the difference between the objective of \eqref{eq:Prho} at the current
allocation and its minimum. Third, we bound the energy along the flow, which rests on four lemmas.

\subsubsection{Goal of the Proof}
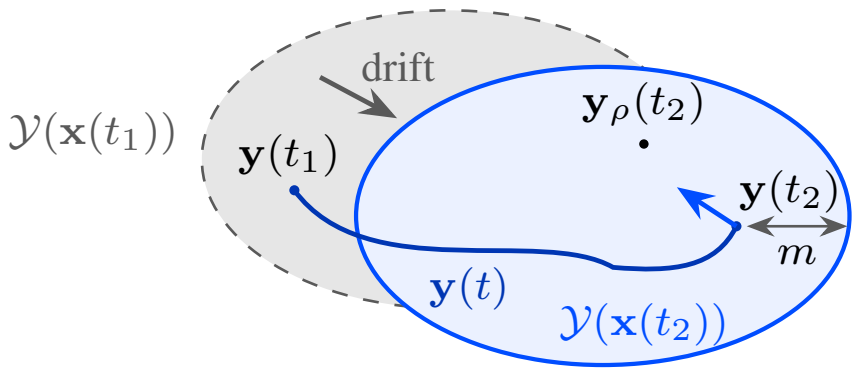
\begin{figure}[t]
\centering
\begin{tikzpicture}[scale=0.68,>=Stealth,font=\footnotesize]
\fill[figgray!15] (-1.5,0.55) ellipse (2.4 and 1.45);
\draw[figgray,line width=0.5pt,dashed] (-1.5,0.55) ellipse (2.4 and 1.45);
\fill[propblue!8] (0,0) ellipse (2.4 and 1.45);
\draw[propblue,line width=0.8pt] (0,0) ellipse (2.4 and 1.45);
\node[figgray,left] at (-3.95,0.8) {$\Y(\mathbf x(t_1))$};
\node[propblue] at (0.4,-1.05) {$\Y(\mathbf x(t_2))$};
\draw[->,figgray,line width=0.9pt] (-2.75,1.35) -- (-2.0,0.95) node[above,pos=0.6,xshift=6pt] {drift};
\draw[propblue!70!black,line width=0.9pt] (-3.0,0.25) .. controls (-2.3,-0.7) and (-0.6,-0.1) .. (0.1,-0.5) .. controls (0.7,-0.55) and (1.1,-0.5) .. (1.3,-0.1);
\fill[propblue!70!black] (-3.0,0.25) circle (1.4pt) node[above,black,xshift=-1pt,yshift=-1pt] {$\mathbf y(t_1)$};
\fill[propblue!70!black] (1.3,-0.1) circle (1.4pt) node[above right,black,xshift=-3pt,yshift=-1pt] {$\mathbf y(t_2)$};
\node[propblue!70!black] at (-1.3,-0.7) {$\mathbf y(t)$};
\fill (0.4,0.7) circle (1.3pt) node[above,black] {$\mathbf y_\rho(t_2)$};
\draw[->,propblue,line width=0.9pt] (1.3,-0.1) -- (0.72,0.28);
\draw[<->,figgray,line width=0.5pt] (1.4,-0.1) -- (2.38,-0.1) node[below,pos=0.5,black] {$m$};
\end{tikzpicture}
\caption{Idea of the proof of Theorem~\ref{thm:tv}. The set $\Y(\mathbf x(t))$ drifts with the
state (gray arrow). The point $\mathbf y(t)$ follows the flow \eqref{eq:flow} (blue curve), and
$m$ is its smallest margin. Near the boundary, the descent toward $\mathbf y_\rho(t)$ (blue
arrow, Lemma~\ref{alem:repulsion}) dominates the drift, so $m\ge\underline m$. Blue is the color
of the proposed flow in Figs.~\ref{fig:feas} and~\ref{fig:opt}.}
\label{fig:race}
\end{figure}

As shown in Fig.~\ref{fig:race}, $\Y(\mathbf{x}(t))$ varies with the state, with the gray and blue regions corresponding to
times $t_1$ and $t_2$, respectively. The allocation $\mathbf{y}(t)$ generated by
\eqref{eq:flow} must remain in this time-varying set. We quantify its proximity to
infeasibility through the smallest feasibility margin
\[
m(t)=\min_{i\in\M}\bigl(-\margin{i}(\mathbf{y}(t),\mathbf{x}(t))\bigr).
\]
The goal is therefore to show that there exists $\underline m>0$ such that
$m(t)\ge\underline m$ for all $t\ge0$.

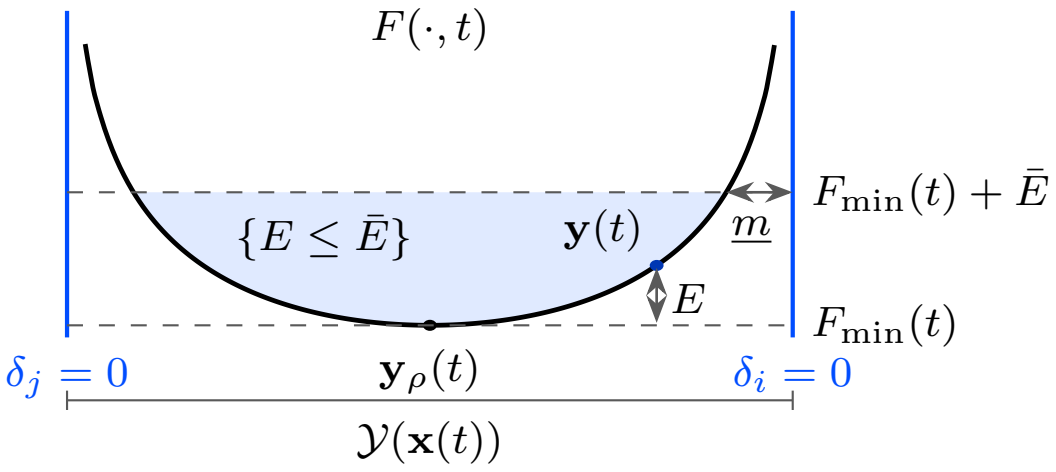
\begin{figure}[t]
\centering
\begin{tikzpicture}[>=Stealth,font=\footnotesize,yscale=0.8]
\draw[propblue,line width=0.8pt] (-2.4,-0.1) -- (-2.4,2.6);
\draw[propblue,line width=0.8pt] (2.4,-0.1) -- (2.4,2.6);
\node[propblue,below] at (-2.4,-0.1) {$\margin{j}=0$};
\node[propblue,below] at (2.4,-0.1) {$\margin{i}=0$};
\draw[figgray,line width=0.4pt] (-2.4,-0.62) -- (2.4,-0.62);
\draw[figgray,line width=0.4pt] (-2.4,-0.54) -- (-2.4,-0.70);
\draw[figgray,line width=0.4pt] (2.4,-0.54) -- (2.4,-0.70);
\node[below] at (0,-0.64) {$\Y(\mathbf x(t))$};
\fill[propblue!12] plot[domain=-1.96:1.96,samples=60,smooth] (\x,{-ln(1-(\x/2.4)*(\x/2.4))}) -- (1.96,1.1) -- (-1.96,1.1) -- cycle;
\node at (-0.7,0.72) {$\{E\le\bar E\}$};
\draw[black,line width=0.9pt,domain=-2.28:2.28,samples=90,smooth] plot (\x,{-ln(1-(\x/2.4)*(\x/2.4))});
\node at (0,2.45) {$F(\cdot,t)$};
\fill (0,0) circle (1.3pt) node[below,yshift=-1pt] {$\mathbf y_\rho(t)$};
\draw[figgray,dashed,line width=0.4pt] (-2.4,0) -- (2.4,0) node[right,black] {$F_{\min}(t)$};
\draw[figgray,dashed,line width=0.4pt] (-2.4,1.1) -- (2.4,1.1) node[right,black] {$F_{\min}(t)+\bar E$};
\draw[<->,figgray,line width=0.5pt] (1.96,1.1) -- (2.4,1.1) node[below,pos=0.5,black,xshift=-1.5pt,yshift=-1pt] {$\underline m$};
\fill[propblue!70!black] (1.5,0.495) circle (1.3pt) node[above left,black,xshift=1pt,yshift=-1pt] {$\mathbf y(t)$};
\draw[<->,figgray,line width=0.5pt] (1.5,0.02) -- (1.5,0.475) node[right,pos=0.45,black,xshift=-1pt] {$E$};
\end{tikzpicture}
\caption{The objective $F$ of \eqref{eq:Prho} along a line through $\mathbf y_\rho(t)$, the
energy $E$ of $\mathbf y(t)$, and the sublevel set $\{E\le\bar E\}$ (shaded), on which
the smallest margin is at least $\underline m$ (Proposition~\ref{aprop:convert}).}
\label{fig:bowl}
\end{figure}
\subsubsection{From the Margin to the Energy}

To bound $m(t)$ from below, we introduce the energy function
\[
E(t)=F(\mathbf{y}(t),\mathbf{x}(t))-F_{\min}(t),
\]
where $F$ is defined in \eqref{eq:Prho} and $F_{\min}(t)=F(\mathbf{y}_\rho(t),\mathbf{x}(t))$ is its
minimum at time $t$. Since the logarithmic barrier in $F$
diverges as any feasibility margin $\delta_i$ approaches zero, an upper bound on $E$, together with a
uniform bound on $F_{\min}$, prevents the allocation from approaching the boundary of
$\Y(\mathbf{x}(t))$. Fig.~\ref{fig:bowl} illustrates this relation. The sublevel set
$\{E\le\bar E\}$ corresponds to the allocations whose objective value does not exceed
$F_{\min}(t)+\bar E$. Proposition~\ref{aprop:convert} shows that this sublevel set admits a
uniform positive lower bound $\underline m$ on the feasibility margins and that the solution is
then defined on $[0,\infty)$. It therefore remains
to establish a uniform bound $E\le\bar E$ along the flow, which is done in
Proposition~\ref{aprop:energy}.

\subsubsection{Bound on the Energy}
We next show that $E\le\bar E$ along the flow \eqref{eq:flow}. The energy varies for two
reasons. The state $\mathbf{x}(t)$ changes the objective $F(\cdot,\mathbf{x}(t))$ and its
minimum $F_{\min}(t)$, and the flow changes the allocation $\mathbf{y}(t)$. Away from the
boundary of $\Y(\mathbf{x}(t))$, all relevant quantities are uniformly bounded. The critical
cases are therefore when the smallest feasibility margin is small and when the active
constraint set changes.

\begin{itemize}
\item \emph{Near the boundary.} Let
$m=\min_{i\in\M}(-\margin{i}(\mathbf{y},\mathbf{x}))$. We separate the contribution of the
state variation from that of the allocation flow.
\begin{itemize}
\item \emph{Motion of the set $\Y(\mathbf{x}(t))$.} For a fixed allocation $\mathbf{y}$, variation of
$\mathbf{x}(t)$ changes both $F(\mathbf{y},\mathbf{x}(t))$ and $F_{\min}(t)$. Under
(A2) of Assumption~\ref{asm:tv}, the resulting increase of the energy is bounded by a term
of order $1/m$ as $m\to0$ (Lemma~\ref{alem:drift}).
\item \emph{Motion of the allocation $\mathbf{y}(t)$.} At a fixed state, \eqref{eq:flow} is the subgradient flow
of $F$ and therefore decreases the frozen-state energy. By (A1), the minimizer
$\mathbf{y}_\rho(t)$ remains uniformly strictly feasible
(Lemma~\ref{alem:interior}). Consequently, when $m$ is small, the norm of a subgradient of
$F$ is bounded from below by a term of order $1/m$, and the corresponding decrease of the
energy is of order $k/m^2$ (Lemma~\ref{alem:repulsion}).
\end{itemize}
Since $k/m^2$ grows faster than $1/m$, the descent dominates the drift near the boundary for
every gain $k>0$, and $E$ decreases there.
\item \emph{At a switch.} When a constraint is added or removed, the active
constraint set and hence the objective $F$ change discontinuously, so the energy may jump.
Assumption~\ref{asm:tv}(A3) ensures that at most one constraint switches at a time and that
this jump is uniformly bounded (Lemma~\ref{alem:switch}). The decrease of the energy over
the dwell time between successive switches compensates for these bounded jumps.
\end{itemize}
Together, these facts give $E\le\bar E$ along the flow (Proposition~\ref{aprop:energy}), and
Proposition~\ref{aprop:convert} then gives $m(t)\ge\underline m$ on the interval of existence of
the solution, which is therefore $[0,\infty)$. This proves Theorem~\ref{thm:tv}.

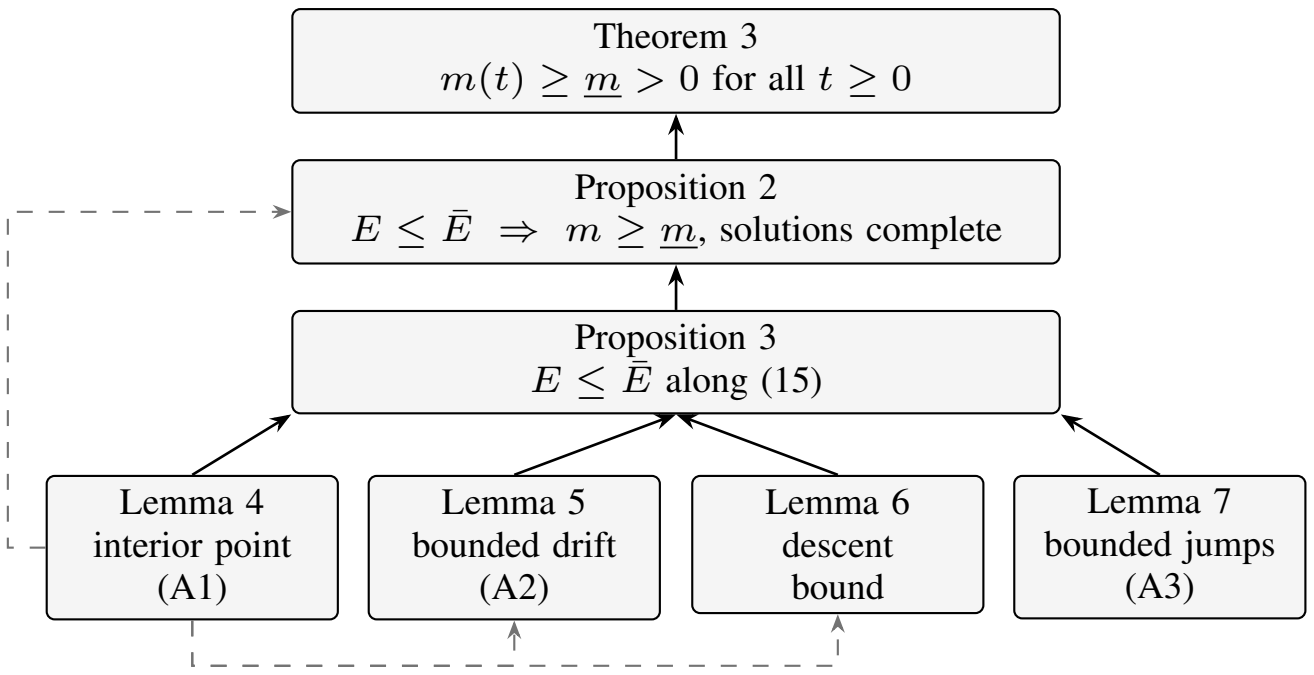
\begin{figure}[t]
\centering
\begin{tikzpicture}[font=\scriptsize,
  box/.style={draw,rounded corners=1.5pt,align=center,inner sep=2.5pt,fill=black!4,line width=0.4pt},
  arr/.style={-{Stealth[length=4pt]},line width=0.5pt},
  dep/.style={-{Stealth[length=3.5pt]},line width=0.4pt,black!55,dashed}]
\node[box,text width=4.9cm] (thm) at (0,0)
  {Theorem~\ref{thm:tv}\\ \mbox{$m(t)\ge\underline m>0$} for all \mbox{$t\ge0$}};
\node[box,text width=4.9cm,anchor=north] (p1) at ([yshift=-0.3cm]thm.south)
  {Proposition~\ref{aprop:convert}\\ \mbox{$E\le\bar E\ \Rightarrow\ m\ge\underline m$}, solutions complete};
\node[box,text width=4.9cm,anchor=north] (p2) at ([yshift=-0.3cm]p1.south)
  {Proposition~\ref{aprop:energy}\\ \mbox{$E\le\bar E$} along \eqref{eq:flow}};
\node[box,text width=1.75cm,anchor=north] (l1) at ([xshift=-3.2cm,yshift=-0.4cm]p2.south)
  {Lemma~\ref{alem:interior}\\ interior point\\ (A1)};
\node[box,text width=1.75cm,anchor=north] (l2) at ([xshift=-1.07cm,yshift=-0.4cm]p2.south)
  {Lemma~\ref{alem:drift}\\ bounded drift\\ (A2)};
\node[box,text width=1.75cm,anchor=north] (l3) at ([xshift=1.07cm,yshift=-0.4cm]p2.south)
  {Lemma~\ref{alem:repulsion}\\ descent\\ bound};
\node[box,text width=1.75cm,anchor=north] (l4) at ([xshift=3.2cm,yshift=-0.4cm]p2.south)
  {Lemma~\ref{alem:switch}\\ bounded jumps\\ (A3)};
\draw[arr] (p1.north) -- (thm.south);
\draw[arr] (p2.north) -- (p1.south);
\draw[arr] (l1.north) -- (p2.south west);
\draw[arr] (l2.north) -- (p2.south);
\draw[arr] (l3.north) -- (p2.south);
\draw[arr] (l4.north) -- (p2.south east);
\draw[dep] (l1.south) -- ++(0,-0.3) -| (l2.south);
\draw[dep] (l1.south) -- ++(0,-0.3) -| (l3.south);
\draw[dep] (l1.west) -- ++(-0.25,0) |- (p1.west);
\end{tikzpicture}
\caption{Structure of the proof of Theorem~\ref{thm:tv}. An arrow points from a result to the
result that uses it. The dashed arrows mark the three further uses of Lemma~\ref{alem:interior},
in Proposition~\ref{aprop:convert} and Lemmas~\ref{alem:drift} and~\ref{alem:repulsion}. (A1)--(A3) are the conditions of
Assumption~\ref{asm:tv}.}
\label{fig:structure}
\end{figure}

\subsection{Propositions and Lemmas}\label{sec:statements}
Fig.~\ref{fig:structure} shows how the results below depend on each other. The
propositions are proved in Section~\ref{sec:propproofs} and the lemmas in
Appendix~\ref{app:lemmas}. Throughout, $\mathbf{x}:[0,\infty)\to\R^n$ is a state trajectory along which
Assumptions~\ref{asm:W} and~\ref{asm:tv} hold, $k>0$, $\mathbf{y}(0)\in\Yint(\mathbf{x}(0))$,
and $\mathbf{y}(t)$ denotes a maximal solution of \eqref{eq:flow}. For notational convenience,
we write
\begin{align*}
m_i(\mathbf{y},t)&=-\margin{i}(\mathbf{y},\mathbf{x}(t)), & F(\mathbf{y},t)&=F(\mathbf{y},\mathbf{x}(t)),\\
\mathbf{y}_\rho(t)&=\mathbf{y}_\rho(\mathbf{x}(t)), & F_{\min}(t)&=F(\mathbf{y}_\rho(t),t),\\
E(t)&=F(\mathbf{y}(t),t)-F_{\min}(t), & m(\mathbf{y},t)&=\min_{i\in\M}m_i(\mathbf{y},t).
\end{align*}
Let $\underline r$ and $\underline s$ be as in (A1) and
(A3), $\bar V=\max_{\ell\in\mathcal L}\abs{V_\ell}$, let $\bar M\ge\underline s$ bound
$m_i$ on $\Y(\mathbf{x}(t))$ for all $i$ and $t$, and let $\bar J$ bound the cost of
\eqref{eq:central} on $\mathcal{U}$. Both bounds exist by compactness of the input sets
and (A2). Finally, let
\begin{equation}\label{eq:Fbar}
\bar F=\bar J+\rho N\log\frac{\bar V}{\underline r}.
\end{equation}

\begin{proposition}[Margin bound and completeness]\label{aprop:convert}
\eqref{eq:flow} has maximal solutions. If a maximal solution satisfies $E(t)\le\bar E$
for some constant $\bar E$ wherever it is defined, then it is defined on $[0,\infty)$ and
\begin{equation}\label{eq:mlow}
m(t)\ge\underline m:=\bar M^{-(N-1)}\,e^{-(\bar E+\bar F)/\rho}>0
\qquad\forall t\ge0.
\end{equation}
\end{proposition}

\begin{lemma}[Uniform interior point]\label{alem:interior}
For every $t\ge0$, $F_{\min}(t)\le\bar F$ and
\begin{equation}\label{eq:margrho}
m_i(\mathbf{y}_\rho(t),t)\ge\underline\delta:=\frac{\underline r}{\bar V}
\Big(\frac{\underline r}{\bar V\bar M}\Big)^{N-1}e^{-\bar J/\rho}
\qquad\forall i\in\M.
\end{equation}
\end{lemma}

\begin{lemma}[Bounded drift]\label{alem:drift}
Let $\bar u$ bound $\norm{\mathbf{u}_i}$ on $\Ubox{i}$ for all $i$, and, with $D$ as in (A2), let
\[
\begin{gathered}
A=D(1+\bar u)(\bar J+\rho N),\qquad A_2=DN\sqrt{2\bar J},\\
C=\frac{2A}{\underline\delta}+A_2.
\end{gathered}
\]
Let $\mathbf y\in\mathcal R$ and let $E_{\mathbf y}(\tau)=F(\mathbf y,\tau)-F_{\min}(\tau)$ be
the energy of the fixed allocation $\mathbf y$. Then $E_{\mathbf y}$ is locally Lipschitz on every
nonswitching interval on which $\mathbf y\in\Yint(\mathbf{x}(\tau))$, and for almost every such
$\tau$, with $m=\min_{i\in\M}m_i(\mathbf y,\tau)$, the drift of the state raises the energy at
most at the rate
\begin{equation}\label{eq:drift}
\dot E_{\mathbf y}(\tau)\le\frac{A}{m}+A_2+C.
\end{equation}
\end{lemma}

\begin{lemma}[Descent bound near the boundary]\label{alem:repulsion}
Let $\bar d$ bound the diameter of $\Y(\mathbf{x}(t))$ for all $t$, which exists by
Proposition~\ref{prop:structure}(ii) and (A2). Let $t$ be a nonswitching time and $\mathbf y\in\Yint(\mathbf{x}(t))$ with
$m=\min_{i\in\M}m_i(\mathbf y,t)\le m^\star:=\underline\delta/(4N)$. Then the energy
$E_t(\mathbf y)=F(\mathbf y,t)-F_{\min}(t)$ of the frozen state $\mathbf x(t)$ satisfies, along
$\dot{\mathbf y}=-k\mathbf g$ with $\mathbf g\in\partial E_t(\mathbf y)=\partial_{\mathbf y}F(\mathbf y,t)$
and for every gain $k>0$,
\begin{equation}\label{eq:kdesc}
\dot E_t\le-k\norm{\mathbf g}^2\le-\frac{\rho^2\underline\delta^2}{4\bar d^2}\cdot\frac{k}{m^2}
\end{equation}
wherever $E_t(\mathbf y(\cdot))$ and $\mathbf y(\cdot)$ are differentiable.
\end{lemma}

\begin{lemma}[Bounded jumps at switches]\label{alem:switch}
Let $\Delta=\rho\bar V\log(\bar M/\underline s)$. Then, at every switching instant $t_s$,
\begin{equation}\label{eq:Ejump}
E(t_s^+)\le E(t_s^-)+\Delta.
\end{equation}
\end{lemma}

\begin{proposition}[Energy bound]\label{aprop:energy}
Let
\begin{equation}\label{eq:consts}
\begin{gathered}
B=A_2+C+\frac{\Delta}{T_d},\quad\,\,\,
\kappa=\frac{k\rho^2\underline\delta^2}{4\bar d^2},\\
m_k=\min\Big\{m^\star,\frac{\kappa}{A+\sqrt{B\kappa}}\Big\},\quad
\hat E=\bar J+\rho N\log\frac{\bar M}{m_k}.
\end{gathered}
\end{equation}
Then every maximal solution of \eqref{eq:flow} satisfies
\begin{equation}\label{eq:Ebar}
E(t)\le\bar E:=\max\{E(0),\hat E\}+\Delta
\end{equation}
on its interval of existence.
\end{proposition}

\subsection{Proofs of Propositions~\ref{aprop:convert} and~\ref{aprop:energy}}\label{sec:propproofs}

\begin{proof}[Proof of Proposition~\ref{aprop:convert}]
The proof consists of three parts. We first prove the existence of solutions of
\eqref{eq:flow}, then the bound \eqref{eq:mlow} wherever a solution is defined, and finally that
every maximal solution is defined on $[0,\infty)$.

\emph{Existence of solutions.}
Between two switching instants, \eqref{eq:flow} is the
differential inclusion $\dot{\mathbf y}\in-k\partial_{\mathbf y}F(\mathbf y,t)$. For
$\mathbf y\in\Yint(\mathbf{x}(t))$, its right-hand side has the following properties.
\begin{enumerate}
\item \emph{Nonempty compact convex values}, since $F(\cdot,t)$ is finite and convex on
the open set $\Yint(\mathbf{x}(t))$ \cite[Thm.~23.4]{rockafellar1970}.
\item \emph{Local boundedness.} By Lemma~\ref{lem:flow}, every velocity has the blocks
$-k\mathbf W_\ell^\T(\boldsymbol\lambda^\ell+\rho\boldsymbol\beta^\ell)$ for optimal
multipliers of \eqref{eq:localgen} and \eqref{eq:lp}, with $\beta_i^\ell=\nu_i^\ell/m_i$.
Here $\nu_i^\ell\in[0,1]$ by Proposition~\ref{prop:structure}(i), and
$\sum_{\ell\in\mathcal L_i(t)}\lambda_i^\ell\le\bar J/m_i$, since duality gives
$0\le\hat J_i\le\tfrac12\norm{\tilde{\mathbf u}_i-\unom{i}}^2
-m_i\sum_{\ell\in\mathcal L_i(t)}\lambda_i^\ell$ for an optimizer
$\tilde{\mathbf u}_i$ of \eqref{eq:lp}. Since $m_i\ge m$, every entry of $\boldsymbol\lambda^\ell$ is at
most $\bar J/m$ and every entry of $\boldsymbol\beta^\ell$ at most $1/m$. Hence, wherever
$m(\mathbf y,t)\ge\varepsilon>0$,
\begin{align*}
\norm{\dot{\mathbf y}}&\le k\sum_{\ell\in\mathcal L(t)}\norm{\mathbf W_\ell}
\big(\norm{\boldsymbol\lambda^\ell}+\rho\norm{\boldsymbol\beta^\ell}\big)\\
&\le\frac{k(\bar J+\rho)}{m}\sum_{\ell\in\mathcal L(t)}
\norm{\mathbf W_\ell}\sqrt{\abs{V_\ell}}\\
&\le\frac{k(\bar J+\rho)}{\varepsilon}\sum_{\ell\in\mathcal L(t)}
\norm{\mathbf W_\ell}\sqrt{\abs{V_\ell}},
\end{align*}
and by continuity of $m$ every point has a neighborhood on which this holds for some
$\varepsilon>0$.
\item \emph{Closed graph.} A multiplier vector is optimal for \eqref{eq:localgen} or
\eqref{eq:lp} if and only if it satisfies the KKT conditions for some
$\mathbf{u}_i\in\Ubox{i}$. These conditions are continuous in the data, which are
continuous in $(\mathbf y,t)$ by \eqref{eq:lens} and (A2), and $\Ubox{i}$ is compact, so
they are preserved under limits, and so is $\beta_i^\ell=\nu_i^\ell/m_i$ with $m_i>0$
continuous.
\end{enumerate}
A locally bounded map with closed graph is upper semicontinuous
\cite[Ch.~1]{aubin1984differential}, so \cite[Prop.~S2]{cortes2008discontinuous} gives
a local Carath\'eodory solution from every such point. At a switching instant $t_s$,
the block $\mathbf{y}^\ell=\mathbf{0}$ of an added constraint is appended by (A3), and
the block of a removed constraint is dropped. Then
$\mathbf{y}(t_s^+)\in\Yint(\mathbf{x}(t_s))$ for the new constraint set, since an added
constraint has slack at least $\underline s$ at $\mathbf{y}^\ell=\mathbf{0}$ for every
input and removing a constraint cannot decrease any margin, so the solution continues
from $\mathbf{y}(t_s^+)$.

\emph{The margin bound.} As in \eqref{eq:Flower}, with $\bar M$ now uniform in $t$,
$F(\mathbf y,t)\ge\rho\log(1/m(\mathbf y,t))-\rho(N-1)\log\bar M$ on
$\Yint(\mathbf{x}(t))$, and $F_{\min}(t)\le\bar F$ by Lemma~\ref{alem:interior}, whose
proof uses only (A1) and Proposition~\ref{prop:structure}(iii). Wherever the solution
is defined, $F(\mathbf y(t),t)=E(t)+F_{\min}(t)\le\bar E+\bar F$, which gives
\eqref{eq:mlow}.

\emph{Completeness.} Let $[t_a,T)$ be the interval of existence of a maximal solution
on a nonswitching interval that starts at $t_a$. By \eqref{eq:mlow}, $m\ge\underline m$
on $[t_a,T)$, so the velocity is bounded there by property 2) with
$\varepsilon=\underline m$. Hence, if $T<\infty$, the limit $\mathbf{y}(T^-)$ exists and
lies in $\Yint(\mathbf{x}(T))$ by continuity of $m$. If $T$ were not a switching
instant, the solution could be extended beyond $T$, contradicting maximality. Hence $T$
is the next switching instant, from which the solution continues as above. Since
switching instants are at least $T_d$ apart by (A3), the solution is defined on
$[0,\infty)$.
\end{proof}

\begin{proof}[Proof of Proposition~\ref{aprop:energy}]
The proof consists of three steps. In Step~1, we show that, along the flow, $\dot E$ is bounded by the
drift due to the state (Lemma~\ref{alem:drift}) minus the descent due to the flow
(Lemma~\ref{alem:repulsion}). To show that $E$ is bounded, we then consider two cases.
In Step~2, we consider the intervals between switches and show that the descent exceeds the
drift whenever $E$ exceeds $\hat E$, so a large energy decreases. In Step~3, we consider the
switches and show that each jump of $E$, which is at most $\Delta$ (Lemma~\ref{alem:switch}), is
removed before the next switch. Therefore, starting from $E(0)$, $E$ never exceeds
$\max\{E(0),\hat E\}+\Delta=\bar E$.

\emph{Step 1 (energy inequality along the flow).} On a nonswitching interval,
$E(t)$ is locally Lipschitz, since $F$ is locally Lipschitz in $\mathbf y$ by the multiplier bounds
in the proof of Proposition~\ref{aprop:convert} and $E_{\mathbf y}$ in $t$ by Lemma~\ref{alem:drift}.
Fix $t$ at which $E$ and $\mathbf y$ are differentiable. For $s>0$ and every
$\boldsymbol\zeta\in\partial_{\mathbf y}F(\mathbf y(t),t)$, convexity gives
\[
\begin{aligned}
E(t)-E(t-s)\le{}&\langle\boldsymbol\zeta,\mathbf y(t)-\mathbf y(t-s)\rangle\\
&+E_{\mathbf y(t-s)}(t)-E_{\mathbf y(t-s)}(t-s).
\end{aligned}
\]
The second line is the
change of the energy of the fixed allocation $\mathbf y(t-s)$ over $[t-s,t]$. By \eqref{eq:drift},
it is at most $s(A/m_s+A_2+C)$, where the smallest margin $m_s$ of $\mathbf y(t-s)$ on
this interval tends to $m$. Dividing by $s$, letting $s\to0$ and taking
$\boldsymbol\zeta=\mathbf g$, where $\dot{\mathbf y}=-k\mathbf g$, gives
\begin{equation}\label{eq:Edot}
\dot E\le\underbrace{\frac{A}{m}+A_2+C}_{\text{drift}}\,\underbrace{-\,k\norm{\mathbf g}^2\vphantom{\frac{A}{m}}}_{\text{descent}}
\qquad\text{a.e.}
\end{equation}

\emph{Step 2 (between switches).} If $m\le m_k$, then \eqref{eq:kdesc} gives
$k\norm{\mathbf g}^2\ge\kappa/m^2$. Moreover, $m\le\kappa/(A+\sqrt{B\kappa})\le\sqrt{\kappa/B}$ gives
$Am\le\kappa A/(A+\sqrt{B\kappa})$ and $Bm^2\le\sqrt{B\kappa}\,m\le\kappa\sqrt{B\kappa}/(A+\sqrt{B\kappa})$, so
$Am+Bm^2\le\kappa$. With $A_2+C=B-\Delta/T_d$, \eqref{eq:Edot} then yields
\begin{equation}\label{eq:Edec}
\dot E\le-\frac{\kappa-Am-Bm^2}{m^2}-\frac{\Delta}{T_d}\le-\frac{\Delta}{T_d}.
\end{equation}
If instead $m\ge m_k$, then $\hat J\le\bar J$, every margin lies between $m_k$ and $\bar M$, and
$F_{\min}\ge-\rho N\log\bar M$, so
\begin{align*}
E&=\hat J+\rho\Psi-F_{\min}\\
&\le\bar J+\rho N\log\frac{1}{m_k}+\rho N\log\bar M=\hat E.
\end{align*}
Hence, if $E>\hat E$, then $m<m_k$, and $E$ decreases at a rate of at least $\Delta/T_d$ by
\eqref{eq:Edec}. Consider a nonswitching interval
$[t_a,t_b)$. Since $E$ is continuous there and cannot increase while it exceeds $\hat E$,
\begin{equation}\label{eq:Einterval}
E(t)\le\max\{E(t_a),\hat E\}.
\end{equation}
Let $t_b-t_a\ge T_d$. If $E>\hat E$ on this interval, then \eqref{eq:Edec} integrated
over it gives $E(t_b^-)\le E(t_a)-\Delta$. Otherwise, $E(\tau)\le\hat E$ at some $\tau$, and
\eqref{eq:Einterval} on $[\tau,t_b)$ gives $E(t_b^-)\le\hat E$. Hence
\begin{equation}\label{eq:Eend}
E(t_b^-)\le\max\{E(t_a)-\Delta,\hat E\}.
\end{equation}

\emph{Step 3 (at a switch).} Let $t_1<t_2<\cdots$ be the switching instants
and $E_0=\max\{E(0),\hat E\}$. We show by induction that $E(t_s^-)\le E_0$ for every $s$ and
$E(t)\le E_0+\Delta$ for all $t$. On $[0,t_1)$, \eqref{eq:Einterval}
gives $E\le E_0$, so $E(t_1^-)\le E_0$. Suppose that $E(t_s^-)\le E_0$. By
Lemma~\ref{alem:switch}, $E(t_s^+)\le E_0+\Delta$. On $[t_s,t_{s+1})$, \eqref{eq:Einterval} with
$t_a=t_s$ gives $E\le\max\{E_0+\Delta,\hat E\}=E_0+\Delta$. Since $t_{s+1}-t_s\ge T_d$ by (A3),
\eqref{eq:Eend} gives $E(t_{s+1}^-)\le\max\{E_0,\hat E\}=E_0$. This completes the induction.
Hence $E(t)\le E_0+\Delta=\bar E$ for all $t$, which is \eqref{eq:Ebar}.
\end{proof}

\section{Simulations}\label{sec:sims}
In this section, we evaluate the flow \eqref{eq:flow} on a multi-robot reach--avoid task with
pairwise and collective constraints, against the centralized QP \eqref{eq:central}, pre-allocation and the subgradient flow \eqref{eq:yflow} of
\cite{tan2025violation}.

\subsection{Simulation Setup}
\subsubsection{Benchmark}
We adopt the double-integrator model of \cite{wang2017safety}. The dynamics enter the flow \eqref{eq:flow} only through
$\mathbf{a}_i^\ell$ and $c_\ell$ in \eqref{eq:ac}. Specifically, we consider $N\in\{8,20\}$ robots with dynamics
\begin{equation*}
\dot{\mathbf{p}}_i=\mathbf{v}_i,\qquad\dot{\mathbf{v}}_i=\mathbf{u}_i,\qquad
\norm{\mathbf{u}_i}_\infty\le\alpha_i,
\end{equation*}
where $\mathbf{p}_i,\mathbf{v}_i\in\R^2$ are the position and velocity of robot $i$ and the bounds
$\alpha_i$ are drawn uniformly from $[0.5,2]$~m/s$^2$. The robots start on a circle
of radius $2$~m ($N=8$) or $3$~m ($N=20$), equally spaced up to a random angular perturbation with standard deviation $0.05$~rad, and move to the start $\mathbf{r}_i$ of the opposite robot under the nominal law
$\unom{i}=-0.25(\mathbf{p}_i-\mathbf{r}_i)-\mathbf{v}_i$. We enforce pairwise collision avoidance
with safety distance $\Ds=0.3$~m within a sensing range of $2$~m ($\abs{V_\ell}=2$), with the
barrier of \cite[eq.~(6)]{wang2017safety} and $\kappa_\ell(h)=h^3$, and a collective constraint
with $\abs{V_\ell}=N$ that keeps
$h_{\mathrm s}=\tfrac1N\sum_{i\in\M}\norm{\mathbf{p}_i-\mathbf{p}_0}^2-r_{\mathrm c}^2\ge0$ around the
workspace center $\mathbf{p}_0$, with $r_{\mathrm c}=1$~m ($N=8$) or $1.2$~m ($N=20$). Since $h_{\mathrm s}$ has relative degree
two, we enforce $h_\ell=\dot h_{\mathrm s}+h_{\mathrm s}$, scaled by the constant $N/(2r_{\mathrm c})$, with $\kappa_\ell(h)=h$. This barrier is
separable, so every robot evaluates $\mathbf{a}_i^\ell$ and its nominal share from its own state.
For the collective constraint, $\mathbf{W}_\ell$ is the Laplacian of a ring over all robots, which satisfies Assumption~\ref{asm:W}
as any connected undirected graph would, and the sampling time is $0.01$~s ($N=8$) or $0.02$~s ($N=20$).

\subsubsection{Compared Methods}
The centralized QP \eqref{eq:central}, solved at every control step at the visited state, provides $J^\star$.
Pre-allocation keeps the fixed partition $\bar\theta_i^\ell=c_i^\ell$,
$\mathbf{y}\equiv\mathbf{0}$. The subgradient flow \eqref{eq:yflow} of \cite{tan2025violation} is \eqref{eq:flow} with $\rho=0$,
applied outside its feasibility assumption. At an infeasible local QP, it uses the multipliers of a penalized QP. The proposed flow \eqref{eq:flow} uses
$\rho\in\{10^{-1},10^{-2},10^{-3}\}$. Both flows use $k=20$ and $20$ Euler sub-steps per control
step, hold $\mathbf{y}$ during the step and start from $\mathbf{y}^\ell=\mathbf{0}$ on newly enforced
constraints. In pre-allocation and the subgradient flow, a robot whose local QP is infeasible brakes, that is, decelerates to rest \cite[Sec.~VI]{wang2017safety}. For the proposed flow, a
sub-step moves no $\theta_i^\ell$ by more than half its robot's margin, and if some
$\margin{i}\ge0$ at a step's start, a restoration rule moves along
$-\mathbf{W}_\ell^\T\boldsymbol\nu^\ell$ with $\nu_i^\ell=0$ where $\margin{i}<0$, within $\mathcal{R}$, until every $\margin{i}<0$, braking after $50$ failed sub-steps.
The frozen instance of Section~\ref{sec:sims}-B uses the same model and parameters with $N=6$
robots placed at random in a square of side $2$~m and $r_{\mathrm c}=0.7$~m, which gives $16$
constraints. The state is held fixed, and only $\mathbf{y}$ evolves under \eqref{eq:flow} from
$\mathbf{y}(0)=\mathbf{0}$, which is strictly feasible, with $k=20$ and $50$ Euler sub-steps of
$2$~ms per iteration over $30$~s.

\begin{figure}[t]\centering
\includegraphics[width=\linewidth]{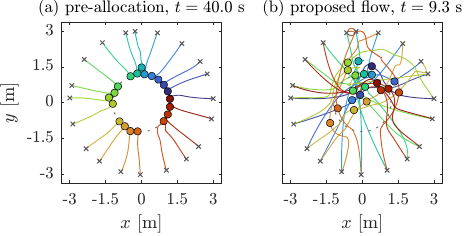}
\caption{Trajectories for $N=20$. (a)~Pre-allocation at the end of its run, where the robots
have stalled on the ring on which the collective constraint is binding. (b)~The
proposed flow with $\rho=10^{-2}$ at its most crowded instant. Disks have diameter $\Ds$,
crosses mark the targets, and the dotted circle has radius $r_{\mathrm c}$.}
\label{fig:traj}
\end{figure}

\begin{figure}[t]\centering
\includegraphics[width=\linewidth]{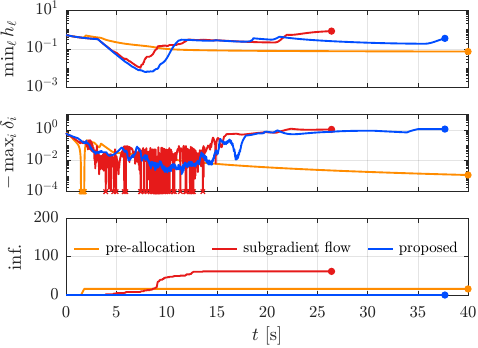}
\caption{Safety and feasibility, $N=20$, for pre-allocation, the subgradient flow and the proposed flow with $\rho=10^{-2}$. Top: smallest
unscaled barrier value $\min_\ell h_\ell$ over the enforced constraints. Middle: margin to infeasibility
$-\max_i\margin{i}$ after each allocation update, on a log scale. A
cross at the bottom edge marks a control step at which a local QP is infeasible, that is, at
which this margin is negative. Bottom: cumulative count of infeasible local QPs (inf.\ in
Table~\ref{tab:results}). Curves end when every robot is within $0.1$~m of its target at rest.}
\label{fig:feas}
\end{figure}

\begin{table}[t]
\caption{Counts inf.\ and rest.\ in robot-steps (see text), completion time $T$ and mean gap $\hat J-J^\star$ over
the steps without braking per run.}
\label{tab:results}
\centering\footnotesize\renewcommand{\arraystretch}{0.92}
\setlength{\tabcolsep}{2.1pt}
\begin{tabular}{@{}lcccccccc@{}}
\toprule
 & \multicolumn{4}{c}{$N=8$} & \multicolumn{4}{c}{$N=20$}\\
\cmidrule(lr){2-5}\cmidrule(l){6-9}
  & inf. & rest. & $T$ [s] & gap & inf. & rest. & $T$ [s] & gap\\
\midrule
centralized QP & 0 & -- & 24.8 & 0 & 0 & -- & 32.1 & 0\\
pre-allocation & 0 & -- & $>40$ & $1.6\cdot10^{-2}$ & 16 & -- & $>40$ & $9.9\cdot10^{-1}$\\
subgradient flow & 0 & 1 & 28.1 & $5.4\cdot10^{-3}$ & 62 & 74 & 26.4 & $1.8\cdot10^{-1}$\\
\multicolumn{9}{@{}l}{proposed flow}\\
\quad$\rho=10^{-1}$ & 0 & 0 & 24.5 & $2.7\cdot10^{-2}$ & 0 & 0 & 28.6 & $1.2\cdot10^{-1}$\\
\quad$\rho=10^{-2}$ & 0 & 0 & 25.5 & $1.8\cdot10^{-3}$ & 0 & 61 & 37.7 & $8.5\cdot10^{-2}$\\
\quad$\rho=10^{-3}$ & 0 & 0 & 24.5 & $3.0\cdot10^{-3}$ & 0 & 328 & 37.2 & $1.4\cdot10^{-1}$\\
\bottomrule
\end{tabular}
\end{table}

\begin{figure}[t]\centering
\includegraphics[width=\linewidth]{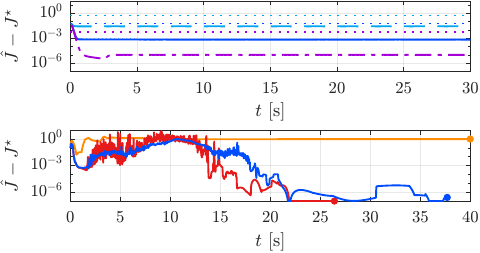}
\caption{Optimality. Top: gap on the frozen instance with six robots for
$\rho=10^{-1},10^{-2},10^{-3}$ (top to bottom), with the bound $N\rho$ dotted. Bottom: gap along
the closed-loop runs, $N=20$, for pre-allocation, the subgradient flow and the proposed flow with $\rho=10^{-2}$, colors as in Fig.~\ref{fig:feas}.}
\label{fig:opt}
\end{figure}

\subsection{Feasibility and Optimality}
Figs.~\ref{fig:traj} and~\ref{fig:feas} and Table~\ref{tab:results} address feasibility. The centralized QP is
feasible at every step, so every infeasible local QP is allocation-induced. For both team
sizes, pre-allocation stalls on the ring where the collective constraint is binding
(Fig.~\ref{fig:traj}(a)) and does not complete within $40$~s. For $N=8$, the count inf.\ is zero for every method. For $N=20$, pre-allocation
meets $16$ infeasible local QPs, the subgradient flow meets $62$ and brakes, and the proposed
flow meets none for all $\rho$ and reaches the targets (Fig.~\ref{fig:traj}(b)). Along each of its runs, $\max_i\margin{i}$ stays negative after each allocation update
(Fig.~\ref{fig:feas}, middle). For $N=20$, it rises at most to $-2.0\cdot10^{-2}$,
$-1.4\cdot10^{-3}$ and $-2.1\cdot10^{-4}$ for $\rho=10^{-1},10^{-2},10^{-3}$, so the margins are
of the order of $\rho$. The rest.\ column counts, for the two flows, the robot-steps with $\margin{i}\ge0$ at a
step's start, $0$, $61$ and $328$ for the proposed flow and $N=20$, which Theorem~\ref{thm:tv} does not cover, since
$\mathbf{y}$ is held between steps. For the subgradient flow, which has no restoration rule, these
steps simply proceed. For the proposed flow, the restoration rule precedes the local QP, so every applied
input solves a feasible local QP, and braking never occurred. For $\rho=10^{-1}$ and for $N=8$, the restoration rule is never invoked. With a sampling time of $5$~ms
instead of $20$~ms, the rest.\ count drops from $0.16\%$ to $0.01\%$ of the robot-steps for $\rho=10^{-2}$ and from $0.9\%$ to $0.6\%$
for $\rho=10^{-3}$, as the margins of order $\rho$ have to exceed their drift over
one step. The slack $\underline r$ of (A1)
is at least $0.44$ over the runs of Table~\ref{tab:results}, whereas (A3) is not enforced, as pairs are activated without hysteresis. Every enforced barrier $h_\ell$ stays positive along every run
(Fig.~\ref{fig:feas}, top), and so does the barrier of every pair outside the sensing range. The minimum inter-robot distance over all methods and both
team sizes is $0.302$~m, above $\Ds$.

Fig.~\ref{fig:opt} and Table~\ref{tab:results} address optimality. On the frozen instance with
six robots (Fig.~\ref{fig:opt}, top), the gap converges to $2.8\cdot10^{-2}$, $7.3\cdot10^{-4}$
and $1.1\cdot10^{-5}$ for $\rho=10^{-1},10^{-2},10^{-3}$, below the bound $N\rho$ of
Theorem~\ref{thm:opt} and decreasing with $\rho$. In the closed loop (Fig.~\ref{fig:opt}, bottom), the
mean gap of the proposed flow, taken over each run's own horizon, is $8.5\cdot10^{-2}$ to
$1.4\cdot10^{-1}$ for $N=20$, below the $1.8\cdot10^{-1}$ of the subgradient flow and the
$9.9\cdot10^{-1}$ of pre-allocation. For $N=8$, the proposed flow has a smaller gap than the subgradient flow for
$\rho=10^{-2}$ and $10^{-3}$, and a larger one for $\rho=10^{-1}$. Completion is set by a few robots meeting near their targets, so neither $T$ nor
the gap is monotone in $\rho$. For $N=20$, the time by which $90\%$ of the robots arrive,
$27.4$, $28.9$ and $30.2$~s for $\rho=10^{-1},10^{-2},10^{-3}$, grows as $\rho$ shrinks. One
control step of the proposed flow takes at most about $1.8$~ms per robot for $N=20$ in MATLAB,
including the centralized reference and the diagnostics, against a $20$~ms sampling time.

The $N=20$ results are for one draw of the input bounds $\alpha_i$ and of the initial
positions. To check that they do not depend on this draw, we repeated all $N=20$ runs for four
further draws. In every draw, pre-allocation does not complete within $40$~s and meets infeasible
local QPs in two of the five draws, the subgradient flow meets between $32$ and $62$ infeasible
local QPs and brakes, and the proposed flow meets none for all $\rho$ and completes. Its rest.\
count is $0$ for $\rho=10^{-1}$, between $38$ and $170$ for $\rho=10^{-2}$ and between $217$
and $804$ for $\rho=10^{-3}$. The mean gap for $\rho=10^{-2}$, between $4.1\cdot10^{-2}$ and
$1.4\cdot10^{-1}$, is below that of the subgradient flow in every draw, and for $\rho=10^{-1}$ and $10^{-3}$ in three of the five draws. The minimum inter-robot
distance exceeds $\Ds$ in all runs.

\section{Conclusion}\label{sec:conclusion}

This paper addresses the local feasibility of distributed CBF-QPs, in which every coupling
constraint is allocated among its agents. We express the feasibility of every local QP as a
constraint on the allocation through a feasibility margin, which each agent computes by a local
convex program, and enforce it by a logarithmic barrier. The resulting feasibility-preserving
allocation flow adds one term to the subgradient flow of \cite{tan2025violation} and exchanges
the same number of scalars with the neighbors. For a frozen state, it keeps every local QP
strictly feasible and converges to an allocation whose cost exceeds the centralized optimum by a
gap that is tunable through the barrier weight. In the closed loop, it keeps every local QP strictly feasible for every positive
gain, so the team is safe at all times. In the simulations, the proposed flow met no infeasible
local QP and completed the task in every run, whereas pre-allocation did not complete the task
and the subgradient flow met infeasible local QPs and braked for the larger team. Future work includes the
sampled-data implementation, the optimality gap along closed-loop trajectories and
allocation-induced phenomena such as stalls and deadlocks \cite{grover2023deadlock,jankovic2024multiagent}.

\appendices
\section{Proofs of Lemmas~\ref{alem:interior}--\ref{alem:switch}}\label{app:lemmas}

\begin{proof}[Proof of Lemma~\ref{alem:interior}]
Fix $t\ge0$ and let $\mathbf{u}\in\mathcal U$ be supplied by (A1), so that the residuals
$r_\ell=\sum_{i\in V_\ell}\mathbf{a}_i^{\ell\T}\mathbf{u}_i+c_\ell$ satisfy $r_\ell\le-\underline r$ for
all $\ell\in\mathcal L(t)$. The construction in the proof of Lemma~\ref{lem:cost}(iii), applied
to $\mathbf{u}$, gives $\tilde{\mathbf{y}}\in\mathcal{R}$ at which $\mathbf{u}_i$ satisfies every local
constraint \eqref{eq:localcons} with slack $-r_\ell/\abs{V_\ell}\ge\underline r/\bar V$.
Hence $m_i(\tilde{\mathbf{y}},t)\ge\underline r/\bar V$
for every $i$, so $\tilde{\mathbf{y}}\in\Yint(\mathbf{x}(t))$ and
$\Psi(\tilde{\mathbf{y}},t)\le N\log(\bar V/\underline r)$. Moreover, $\hat J(\tilde{\mathbf{y}},t)$ is
at most the cost of $\mathbf{u}$ in \eqref{eq:central}, which is at most $\bar J$. Thus
$F_{\min}(t)\le F(\tilde{\mathbf{y}},t)\le\bar F$ by \eqref{eq:Fbar}, which is the first claim.
For the second claim, the definition of $F$ gives
$F_{\min}(t)=\hat J(\mathbf{y}_\rho(t),\mathbf{x}(t))+\rho\Psi(\mathbf{y}_\rho(t),\mathbf{x}(t))$.
Here $\hat J\ge0$ and $F_{\min}(t)\le\bar F$,
so $\rho\Psi(\mathbf{y}_\rho(t),\mathbf{x}(t))\le\bar F$. Moreover,
with $m_j=m_j(\mathbf{y}_\rho(t),t)$ and $m_j\le\bar M$ for every $j$,
\begin{align*}
\Psi(\mathbf{y}_\rho(t),\mathbf{x}(t))&=\log\frac1{m_i}+\sum_{j\ne i}\log\frac1{m_j}\\
&\ge\log\frac1{m_i}-(N-1)\log\bar M.
\end{align*}
Combining this with $\rho\Psi(\mathbf{y}_\rho(t),\mathbf{x}(t))\le\bar F$, taking exponentials
and inserting \eqref{eq:Fbar} gives \eqref{eq:margrho}.
\end{proof}

\begin{proof}[Proof of Lemma~\ref{alem:drift}]
In this lemma, the allocation $\mathbf y$ is fixed and only the state $\mathbf{x}(\tau)$ moves,
and the goal is to show that $E_{\mathbf y}=F(\mathbf y,\cdot)-F_{\min}$ changes at a bounded
rate. The proof
consists of four steps. Steps~2 and~3 bound the drift of $F(\mathbf y,\cdot)$ and of
$F_{\min}$, and Step~4 subtracts. Step~1 is preparatory. It bounds the drift of the margins,
which enter the barrier term of $F$ in Step~2 and keep the minimizer $\mathbf{y}_\rho(t)$ away
from the boundary at nearby times in Step~3.

\emph{Step 1 (drift of the margins).} Consider a local constraint function
$\mathbf a_i^{\ell\T}\mathbf u_i+\theta_i^\ell$ in \eqref{eq:localcons}. For fixed $\mathbf y$, its
share $\theta_i^\ell=\bar\theta_i^\ell+(\mathbf{W}_\ell\mathbf{y}^\ell)_i$ changes with $t$ only
through $\bar\theta_i^\ell$. By (A2), from $t$ to $t+h$, $\bar\theta_i^\ell$ changes by at most
$D\abs h$ and $\mathbf a_i^\ell$ by at most $D\abs h$, so that $\mathbf a_i^{\ell\T}\mathbf u_i$
changes by at most $D\abs h\norm{\mathbf{u}_i}\le\bar uD\abs h$. Hence the constraint function
changes by at most $\varepsilon=(1+\bar u)D\abs h$, uniformly over $\mathbf{u}_i\in\Ubox{i}$. Since the margin \eqref{eq:lp} is the
smallest $\delta$ that these constraint functions admit, each $m_i(\mathbf y,\cdot)$ changes by at most
$\varepsilon$ as well, that is, it is Lipschitz in $t$ with constant $(1+\bar u)D$.

\emph{Step 2 (drift of $F(\mathbf y,\cdot)$).} For the barrier term
$\rho\Psi(\mathbf y,\cdot)=-\rho\sum_{i\in\M}\log m_i(\mathbf y,\cdot)$, differentiating each term
with respect to $\tau$ gives $-\rho\dot m_i/m_i$, where Step~1 and $m_i\ge m$ bound the modulus
by $\rho(1+\bar u)D/m$. Summing over the $N$ agents, $\rho\Psi(\mathbf y,\cdot)$ changes at a rate
of at most $\rho N(1+\bar u)D/m$. For the cost, let $\mathbf u_i^\star$ solve \eqref{eq:localgen} at
time $t$ and let $\tilde{\mathbf u}_i$ be the input component of an optimizer of \eqref{eq:lp} at
time $t$. Since $\mathbf y\in\Yint(\mathbf{x}(t))$, we have $m>0$, and $\tilde{\mathbf u}_i$ satisfies
all local constraints with slack at least $m_i\ge m>0$. The optimal input $\mathbf u_i^\star$ may
be infeasible at $t+h$, since its slack can be zero, whereas $\tilde{\mathbf u}_i$ remains
feasible but has a larger cost. We therefore mix the two. For sufficiently small $\abs h$, the
convex combination
\[
\mathbf{v}_i=(1-\alpha)\mathbf u_i^\star+\alpha\tilde{\mathbf u}_i,
\qquad \alpha=\frac{\varepsilon}{m},
\]
is feasible at $t+h$. Indeed, at time $t$ every local constraint function is at most
$(1-\alpha)\cdot0+\alpha(-m)=-\varepsilon$ at $\mathbf{v}_i$, and by Step~1 it changes by at most
$\varepsilon$ until $t+h$. Hence
\begin{align*}
\hat J(\mathbf y,t+h)
&\le\sum_{i\in\M}\tfrac12\norm{\mathbf{v}_i-\unom{i}(\mathbf{x}(t+h))}^2\\
&\le(1-\alpha)\hat J(\mathbf y,t)+\alpha\bar J+A_2\abs h+O(h^2),
\end{align*}
where the first inequality holds since $\mathbf{v}_i$ is feasible for the local QP at $t+h$, whose
optimal value $\hat J_i$ is therefore at most the cost at $\mathbf{v}_i$, and the second follows
from the convexity of the cost, with $\alpha\bar J$ bounding
$\alpha\sum_i\tfrac12\norm{\tilde{\mathbf u}_i-\unom{i}(\mathbf{x}(t))}^2$
by the definition of $\bar J$, and $A_2\abs h$ accounting for the change of $\unom{i}$ by at most
$D\abs h$, which contributes $\norm{\mathbf{v}_i-\unom{i}(\mathbf{x}(t))}D\abs h\le\sqrt{2\bar J}D\abs h$
per agent up to $O(h^2)$. Since $\hat J\ge0$ and $\alpha\bar J=(1+\bar u)D\bar J\abs h/m$, this
gives $\hat J(\mathbf y,t+h)-\hat J(\mathbf y,t)\le((1+\bar u)D\bar J/m+A_2)\abs h+O(h^2)$.
Exchanging the roles of $t$ and $t+h$, where the margins are at least $m-\varepsilon$, gives
the reverse inequality with $m-\varepsilon$ in place of $m$. Hence the rate of change of
$\hat J(\mathbf y,\cdot)$ is at most $(1+\bar u)D\bar J/m+A_2$. Since
$F(\mathbf y,\cdot)=\hat J(\mathbf y,\cdot)+\rho\Psi(\mathbf y,\cdot)$, the rate of change of
$F(\mathbf y,\cdot)$ is at most the sum of the two rates, which equals $A/m+A_2$ by the
definition of $A$. Hence
\[
\limsup_{h\to0}\frac{\abs{F(\mathbf y,t+h)-F(\mathbf y,t)}}{\abs h}\le\frac{A}{m}+A_2,
\]
so $F(\mathbf y,\cdot)$ is locally Lipschitz.

\emph{Step 3 (drift of $F_{\min}$).} Fix $t$ and keep the allocation $\mathbf{y}_\rho(t)$ fixed
while $\tau$ varies. By \eqref{eq:margrho}, $m_i(\mathbf{y}_\rho(t),t)\ge\underline\delta$ for all
$i$. By Step~1, $\tau\mapsto m_i(\mathbf{y}_\rho(t),\tau)$ is Lipschitz with constant $(1+\bar u)D$,
so
\begin{align*}
m_i(\mathbf{y}_\rho(t),\tau)&\ge m_i(\mathbf{y}_\rho(t),t)-(1+\bar u)D\abs{\tau-t}\\
&\ge\underline\delta-(1+\bar u)D\abs{\tau-t}.
\end{align*}
The right-hand side is at least $\underline\delta/2$ whenever
$\abs{\tau-t}\le\underline\delta/(2(1+\bar u)D)$. For such $\tau$, the fixed allocation
$\mathbf{y}_\rho(t)$ thus lies in $\Yint(\mathbf{x}(\tau))$ with smallest margin at least
$\underline\delta/2$, and the bound of Step~2 applies to it with $m$ replaced by
$\underline\delta/2$, that is, with the rate $2A/\underline\delta+A_2=C$. Using $\mathbf{y}_\rho(t)$
as a comparison point for the minimum at time $\tau$ gives
\begin{align*}
F_{\min}(\tau)\le F(\mathbf{y}_\rho(t),\tau)&\le F(\mathbf{y}_\rho(t),t)+C\abs{\tau-t}\\
&=F_{\min}(t)+C\abs{\tau-t}.
\end{align*}
Reversing the roles of $t$ and $\tau$ gives the reverse inequality. Hence $F_{\min}$ is locally
Lipschitz with $\abs{\dot F_{\min}}\le C$ almost everywhere.

\emph{Step 4 (difference).} Combining the bounds of Steps~2 and~3 shows that $E_{\mathbf y}$ is
locally Lipschitz with $\abs{\dot E_{\mathbf y}}\le A/m+A_2+C$ wherever it is differentiable, that
is, almost everywhere, which gives \eqref{eq:drift}.
\end{proof}

\begin{proof}[Proof of Lemma~\ref{alem:repulsion}]
In this lemma, the state is frozen at $\mathbf{x}(t)$ and the allocation moves along the flow
\eqref{eq:flow}, and the goal is to show that $E_t=F(\cdot,t)-F_{\min}(t)$ decreases at a rate
of order $k/m^2$ near the boundary. The first inequality in \eqref{eq:kdesc} is the chain
rule for the convex function $E_t$ along $\dot{\mathbf y}=-k\mathbf g$. The second is a lower
bound on $\norm{\mathbf g}$. We obtain it by pairing $\mathbf g$ with the direction
$\mathbf y-\mathbf y_\rho(t)$ from the minimizer to $\mathbf y$. In this direction, the barrier term
of the agent with the smallest margin is of order $1/m$, whereas the remaining terms of
$\mathbf g$ are bounded from below by constants. The proof consists of four steps. Steps~1 to~3
bound $\norm{\mathbf g}$ from below, and Step~4 gives the first inequality.

\emph{Step 1 (decomposition of the subgradient).} Abbreviate $\mathbf y_\rho=\mathbf y_\rho(t)$
and let $i$ attain $m$. By the proof of Lemma~\ref{lem:flow}, the sum rule and the chain
rule for $-\log(-\cdot)$ give
$\partial_{\mathbf y}F(\mathbf y,t)=\partial\hat J(\mathbf y,\mathbf{x}(t))+\rho\sum_{j\in\M}\partial\margin{j}(\mathbf y,\mathbf{x}(t))/m_j$
with $m_j=-\margin{j}(\mathbf y,\mathbf{x}(t))$. Hence every
$\mathbf g\in\partial_{\mathbf y}F(\mathbf y,t)$ has the form
\[
\begin{aligned}
\mathbf g&=\boldsymbol\xi_0+\rho\sum_{j\in\M}\frac{\boldsymbol\xi_j}{m_j},\\
\boldsymbol\xi_0&\in\partial\hat J(\mathbf y,\mathbf{x}(t)),\qquad
\boldsymbol\xi_j\in\partial\margin{j}(\mathbf y,\mathbf{x}(t)),
\end{aligned}
\]
where $\boldsymbol\xi_0$ comes from the cost and $\boldsymbol\xi_j/m_j$ from the barrier term
$-\rho\log m_j=-\rho\log(-\margin{j})$ of agent $j$.

\emph{Step 2 (pairing with $\mathbf y-\mathbf y_\rho$).} We bound the inner product of each term
with $\mathbf y-\mathbf y_\rho$ from below by the subgradient inequality. For the cost, the
subgradient inequality gives
$\langle\boldsymbol\xi_0,\mathbf y-\mathbf y_\rho\rangle\ge\hat J(\mathbf y,\mathbf{x}(t))-\hat J(\mathbf y_\rho,\mathbf{x}(t))$.
Here $\hat J(\mathbf y,\mathbf{x}(t))\ge J^\star(\mathbf{x}(t))$ by \eqref{eq:Jhat}, and
$\hat J(\mathbf y_\rho,\mathbf{x}(t))\le J^\star(\mathbf{x}(t))+N\rho$ by Theorem~\ref{thm:opt}(ii),
whose proof does not use Theorem~\ref{thm:tv}. Hence
\[
\langle\boldsymbol\xi_0,\mathbf y-\mathbf y_\rho\rangle\ge-N\rho.
\]
For the margins, the subgradient inequality gives
$\langle\boldsymbol\xi_j,\mathbf y-\mathbf y_\rho\rangle\ge\margin{j}(\mathbf y,\mathbf{x}(t))-\margin{j}(\mathbf y_\rho,\mathbf{x}(t))
=-m_j+m_j(\mathbf y_\rho,t)$, and $m_j(\mathbf y_\rho,t)\ge\underline\delta$ by \eqref{eq:margrho}.
Hence
\[
\langle\boldsymbol\xi_i,\mathbf y-\mathbf y_\rho\rangle\ge\underline\delta-m,
\qquad
\langle\boldsymbol\xi_j,\mathbf y-\mathbf y_\rho\rangle\ge-m_j
\quad(j\ne i),
\]
where for $j\ne i$ the term $\underline\delta$ is dropped.

\emph{Step 3 (lower bound on $\norm{\mathbf g}$).} Inserting the bounds of Step~2 into the
decomposition of Step~1 yields
\begin{align*}
\langle\mathbf g,\mathbf y-\mathbf y_\rho\rangle
&\ge-N\rho+\rho\frac{\underline\delta-m}{m}-\rho(N-1)\\
&=\rho\Big(\frac{\underline\delta}{m}-2N\Big)
\ge\frac{\rho\underline\delta}{2m},
\end{align*}
where the last step uses $m\le m^\star=\underline\delta/(4N)$, that is,
$2N\le\underline\delta/(2m)$. Since $\norm{\mathbf y-\mathbf y_\rho}\le\bar d$, the
Cauchy--Schwarz inequality gives $\norm{\mathbf g}\ge\rho\underline\delta/(2\bar d\,m)$. Squaring
and multiplying by $k$ gives the second inequality in \eqref{eq:kdesc}.

\emph{Step 4 (descent along the flow).} For the first inequality, the convexity of $E_t$ gives
$E_t(\mathbf y(\tau))-E_t(\mathbf y(\tau-s))\le\langle\mathbf g,\mathbf y(\tau)-\mathbf y(\tau-s)\rangle$
for $s>0$, with $\mathbf g\in\partial E_t(\mathbf y(\tau))$. Dividing by $s$ and letting $s\to0$
yields $\dot E_t\le\langle\mathbf g,\dot{\mathbf y}\rangle=-k\norm{\mathbf g}^2$.
\end{proof}

\begin{proof}[Proof of Lemma~\ref{alem:switch}]
In this lemma, constraint $\ell$ is added or removed at $t_s$. This changes the active set,
and with it $F$ and $F_{\min}$, and resets $\mathbf{y}^\ell$. The goal is to show that
$E=F-F_{\min}$ jumps by at most $\Delta$. We bound the jump of $F$ at the current allocation and
the jump of $F_{\min}$ separately and then subtract. The key fact is (A3). At
$\mathbf{y}^\ell=\mathbf{0}$, the share of constraint $\ell$ is $\bar\theta_i^\ell$, so (A3) states
that the local constraint of $\ell$ has slack at least $\underline s$ for every admissible input
of every $i\in V_\ell$. Such a constraint is redundant in the local QP \eqref{eq:localgen},
whose feasible set and optimal value $\hat J_i$ it therefore leaves unchanged, and it enters the
margin program \eqref{eq:lp} only as one more constraint, which cannot lower $m_i$ below $\underline s$. We write $F^-$, $F^+$ for the objective before and after the switch, and
likewise for $F_{\min}$ and $m_i$. We treat the two cases in turn.

\emph{Case 1 (constraint $\ell$ is added).} The reset gives $\mathbf{y}(t_s^+)=(\mathbf{y}(t_s^-),\mathbf{0})$.
First, consider the current value. By the key fact, $\hat J_i$ is unchanged for every $i$, and
for $i\in V_\ell$ the optimizer of the old margin program has old slack $m_i^-$ and new slack at
least $\underline s$, so
$m_i^+\ge\min\{m_i^-,\underline s\}$. Since $m_i^-\le\bar M$, this gives
\[
-\rho\log m_i^+\le-\rho\log m_i^-+\rho\log\frac{\bar M}{\underline s}.
\]
Agents outside $V_\ell$ are unaffected. Since $F=\hat J+\rho\Psi$ with
$\Psi=-\sum_{i\in\M}\log m_i$ and $\hat J$ is unchanged, summing over $i\in V_\ell$ gives
\[
\begin{aligned}
F^+(\mathbf{y}(t_s^+))-F^-(\mathbf{y}(t_s^-))&=\rho\sum_{i\in V_\ell}\big(\log m_i^--\log m_i^+\big)\\
&\le\abs{V_\ell}\,\rho\log\frac{\bar M}{\underline s}\le\Delta,
\end{aligned}
\]
where the last step uses $\abs{V_\ell}\le\bar V$. Second,
consider the minimum. For an allocation $\mathbf y$ that contains the block $\mathbf{y}^\ell$, let $\operatorname{proj}\mathbf y$
be the allocation without this block. By the block
structure of \eqref{eq:lens}, the shares of the old constraints are the same at both. Hence the
post-switch local QP of $i\in V_\ell$ at $\mathbf y$ and its pre-switch local QP at
$\operatorname{proj}\mathbf y$ have the same cost and the same constraints for the old indices,
since the data are continuous at $t_s$ by (A2). The post-switch QP has constraint $\ell$ in
addition, so its feasible set is contained in that of the pre-switch QP, and $\hat J_i^+(\mathbf y)\ge
\hat J_i^-(\operatorname{proj}\mathbf y)$, and since its margin program has one more constraint, $m_i^+(\mathbf y)\le m_i^-(\operatorname{proj}\mathbf y)$. Hence
$F^+(\mathbf y)\ge F^-(\operatorname{proj}\mathbf y)$, and minimizing both sides over $\mathbf y$
gives $F^+_{\min}\ge F^-_{\min}$. Subtracting the two bounds gives
$E(t_s^+)\le E(t_s^-)+\Delta$.

\emph{Case 2 (constraint $\ell$ is removed).} Here $\mathbf{y}(t_s^+)=\operatorname{proj}\mathbf{y}(t_s^-)$.
First, removing a constraint enlarges the feasible set of the local QP and drops a constraint from
the margin program, so $\hat J_i^+\le\hat J_i^-$ and $m_i^+\ge m_i^-$ for
every $i$, and $F^+(\mathbf{y}(t_s^+))\le F^-(\mathbf{y}(t_s^-))$. Second, let $\mathbf{y}_\rho^+$ be a
post-switch minimizer and extend it by $\mathbf{y}^\ell=\mathbf{0}$ to a pre-switch allocation
$\hat{\mathbf{y}}$. By the key fact, applied to the removed constraint at $\hat{\mathbf{y}}$, the
argument of Case~1 gives $F^-(\hat{\mathbf{y}})\le F^+(\mathbf{y}_\rho^+)+\Delta=F^+_{\min}+\Delta$,
so $F^-_{\min}\le F^+_{\min}+\Delta$. Subtracting the two bounds gives
$E(t_s^+)\le E(t_s^-)+\Delta$, which is \eqref{eq:Ejump} in both cases.
\end{proof}

\bibliographystyle{IEEEtran}
\bibliography{refs}

@article{wang2017safety,
  author  = {Wang, Li and Ames, Aaron D. and Egerstedt, Magnus},
  title   = {Safety Barrier Certificates for Collisions-Free Multirobot Systems},
  journal = {IEEE Trans. Robot.},
  volume  = {33},
  number  = {3},
  pages   = {661--674},
  year    = {2017},
  doi     = {10.1109/TRO.2017.2659727}
}

@article{tan2025violation,
  author  = {Tan, Xiao and Liu, Changxin and Johansson, Karl H. and Dimarogonas, Dimos V.},
  title   = {A Continuous-Time Violation-Free Multiagent Optimization Algorithm and Its Applications to Safe Distributed Control},
  journal = {IEEE Trans. Autom. Control},
  volume  = {70},
  number  = {8},
  pages   = {5114--5128},
  year    = {2025},
  doi     = {10.1109/TAC.2025.3539332}
}

@article{liu2026violation,
  author  = {Liu, Changxin and Tan, Xiao and Wu, Xuyang and Dimarogonas, Dimos V. and Johansson, Karl H.},
  title   = {Achieving Violation-Free Distributed Optimization under Coupling Constraints},
  journal = {Automatica},
  volume  = {185},
  pages   = {112774},
  year    = {2026},
  doi     = {10.1016/j.automatica.2025.112774}
}

@inproceedings{decarli2024connectivity,
  author    = {De Carli, Nicola and Salaris, Paolo and Robuffo Giordano, Paolo},
  title     = {Distributed Control Barrier Functions for Global Connectivity Maintenance},
  booktitle = {Proc. IEEE Int. Conf. Robot. Autom.},
  pages     = {12048--12054},
  year      = {2024},
  doi       = {10.1109/ICRA57147.2024.10610611}
}

@inproceedings{mestres2023anytime,
  author    = {Mestres, Pol and Cort{\'e}s, Jorge},
  title     = {Distributed and Anytime Algorithm for Network Optimization Problems with Separable Structure},
  booktitle = {Proc. IEEE Conf. Decis. Control},
  pages     = {5463--5468},
  year      = {2023},
  doi       = {10.1109/CDC49753.2023.10384217}
}

@article{mestres2024safe,
  author  = {Mestres, Pol and Nieto-Granda, Carlos and Cort{\'e}s, Jorge},
  title   = {Distributed Safe Navigation of Multi-Agent Systems Using Control Barrier Function-Based Controllers},
  journal = {IEEE Robot. Autom. Lett.},
  volume  = {9},
  number  = {7},
  pages   = {6760--6767},
  year    = {2024},
  doi     = {10.1109/LRA.2024.3414268}
}

@article{wang2025rsdd,
  author  = {Wang, Han and Papachristodoulou, Antonis and Margellos, Kostas},
  title   = {Distributed Safe Control Design and Probabilistic Safety Verification for Multi-Agent Systems},
  journal = {Automatica},
  volume  = {179},
  pages   = {112393},
  year    = {2025},
  doi     = {10.1016/j.automatica.2025.112393}
}

@misc{cheng2026timevarying,
  author = {Cheng, Shiyu and Niu, Luyao and Ramasubramanian, Bhaskar and Clark, Andrew and Poovendran, Radha},
  title  = {Distributed Safety-Critical Control of Multi-Agent Systems with Time-Varying Communication Topologies},
  year   = {2026},
  howpublished = {arXiv:2604.00429}
}

@article{lindemann2020stl,
  author  = {Lindemann, Lars and Dimarogonas, Dimos V.},
  title   = {Barrier Function Based Collaborative Control of Multiple Robots under Signal Temporal Logic Tasks},
  journal = {IEEE Trans. Control Netw. Syst.},
  volume  = {7},
  number  = {4},
  pages   = {1916--1928},
  year    = {2020},
  doi     = {10.1109/TCNS.2020.3014602}
}

@inproceedings{capelli2020connectivity,
  author    = {Capelli, Beatrice and Sabattini, Lorenzo},
  title     = {Connectivity Maintenance: Global and Optimized Approach through Control Barrier Functions},
  booktitle = {Proc. IEEE Int. Conf. Robot. Autom.},
  pages     = {5590--5596},
  year      = {2020},
  doi       = {10.1109/ICRA40945.2020.9197109}
}

@article{notarnicola2020relaxation,
  author  = {Notarnicola, Ivano and Notarstefano, Giuseppe},
  title   = {Constraint-Coupled Distributed Optimization: A Relaxation and Duality Approach},
  journal = {IEEE Trans. Control Netw. Syst.},
  volume  = {7},
  number  = {1},
  pages   = {483--492},
  year    = {2020},
  doi     = {10.1109/TCNS.2019.2925267}
}

@article{cherukuri2015dispatch,
  author  = {Cherukuri, Ashish and Cort{\'e}s, Jorge},
  title   = {Distributed Generator Coordination for Initialization and Anytime Optimization in Economic Dispatch},
  journal = {IEEE Trans. Control Netw. Syst.},
  volume  = {2},
  number  = {3},
  pages   = {226--237},
  year    = {2015},
  doi     = {10.1109/TCNS.2015.2399191}
}

@article{allibhoy2024safegradient,
  author  = {Allibhoy, Ahmed and Cort{\'e}s, Jorge},
  title   = {Control-Barrier-Function-Based Design of Gradient Flows for Constrained Nonlinear Programming},
  journal = {IEEE Trans. Autom. Control},
  volume  = {69},
  number  = {6},
  pages   = {3499--3514},
  year    = {2024},
  doi     = {10.1109/TAC.2023.3306492}
}

@article{ames2017cbf,
  author  = {Ames, Aaron D. and Xu, Xiangru and Grizzle, Jessy W. and Tabuada, Paulo},
  title   = {Control Barrier Function Based Quadratic Programs for Safety Critical Systems},
  journal = {IEEE Trans. Autom. Control},
  volume  = {62},
  number  = {8},
  pages   = {3861--3876},
  year    = {2017},
  doi     = {10.1109/TAC.2016.2638961}
}

@book{boyd2004convex,
  author    = {Boyd, Stephen and Vandenberghe, Lieven},
  title     = {Convex Optimization},
  publisher = {Cambridge Univ. Press},
  year      = {2004}
}

@article{cortes2008discontinuous,
  author  = {Cort{\'e}s, Jorge},
  title   = {Discontinuous Dynamical Systems},
  journal = {IEEE Control Syst. Mag.},
  volume  = {28},
  number  = {3},
  pages   = {36--73},
  year    = {2008},
  doi     = {10.1109/MCS.2008.919306}
}

@book{aubin1984differential,
  author    = {Aubin, Jean-Pierre and Cellina, Arrigo},
  title     = {Differential Inclusions: Set-Valued Maps and Viability Theory},
  publisher = {Springer},
  year      = {1984}
}

@inproceedings{breeden2023compositions,
  author    = {Breeden, Joseph and Panagou, Dimitra},
  title     = {Compositions of Multiple Control Barrier Functions Under Input Constraints},
  booktitle = {Proc. Amer. Control Conf.},
  year      = {2023},
  pages     = {3688--3695},
  doi       = {10.23919/ACC55779.2023.10156625}
}

@article{grover2023deadlock,
  author  = {Grover, Jaskaran and Liu, Changliu and Sycara, Katia},
  title   = {The Before, During, and After of Multi-Robot Deadlock},
  journal = {Int. J. Robot. Res.},
  volume  = {42},
  number  = {6},
  pages   = {317--336},
  year    = {2023},
  doi     = {10.1177/02783649221074718}
}

@article{jankovic2024multiagent,
  author  = {Jankovic, Mrdjan and Santillo, Mario and Wang, Yan},
  title   = {Multiagent Systems With {CBF}-Based Controllers: Collision Avoidance and Liveness From Instability},
  journal = {IEEE Trans. Control Syst. Technol.},
  volume  = {32},
  number  = {2},
  pages   = {705--712},
  year    = {2024},
  doi     = {10.1109/TCST.2023.3324531}
}

@article{xu2018sharing,
  author  = {Xu, Xiangru},
  title   = {Constrained Control of Input--Output Linearizable Systems Using Control Sharing Barrier Functions},
  journal = {Automatica},
  volume  = {87},
  pages   = {195--201},
  year    = {2018},
  doi     = {10.1016/j.automatica.2017.10.005}
}

@book{rockafellar1970,
  author    = {Rockafellar, R. Tyrrell},
  title     = {Convex Analysis},
  publisher = {Princeton Univ. Press},
  year      = {1970}
}

@misc{sah2026exact,
  author        = {Sah, Chandan Kumar and Keshavan, Jishnu},
  title         = {Exact Feasibility Certification and Optimal Responsibility Allocation for Multi-Robot {CBF} Safety Filters},
  year          = {2026},
  eprint        = {2609.14935},
  archivePrefix = {arXiv},
  primaryClass  = {cs.RO},
  howpublished  = {arXiv:2609.14935}
}

@article{glotfelter2017nonsmooth,
  author  = {Glotfelter, Paul and Cort{\'e}s, Jorge and Egerstedt, Magnus},
  title   = {Nonsmooth Barrier Functions With Applications to Multi-Robot Systems},
  journal = {IEEE Control Syst. Lett.},
  volume  = {1},
  number  = {2},
  pages   = {310--315},
  year    = {2017},
  doi     = {10.1109/LCSYS.2017.2710943}
}

@article{feijer2010primaldual,
  author  = {Feijer, Diego and Paganini, Fernando},
  title   = {Stability of Primal--Dual Gradient Dynamics and Applications to Network Optimization},
  journal = {Automatica},
  volume  = {46},
  number  = {12},
  pages   = {1974--1981},
  year    = {2010},
  doi     = {10.1016/j.automatica.2010.08.011}
}

@article{camisa2021primal,
  author  = {Camisa, Andrea and Farina, Francesco and Notarnicola, Ivano and Notarstefano, Giuseppe},
  title   = {Distributed Constraint-Coupled Optimization via Primal Decomposition over Random Time-Varying Graphs},
  journal = {Automatica},
  volume  = {131},
  pages   = {109739},
  year    = {2021},
  doi     = {10.1016/j.automatica.2021.109739}
}

\end{document}